\documentclass[11pt]{article}
\usepackage[utf8]{inputenc}
\usepackage[T1]{fontenc}
\usepackage{lmodern}
\usepackage[english]{babel}
\usepackage[letterpaper,margin=1in]{geometry}
\usepackage{amsmath,amssymb}
\usepackage{graphicx}
\usepackage{booktabs}
\usepackage{multirow}
\usepackage{microtype}
\usepackage[labelfont=bf,labelsep=period,font=small,figurename=Fig.]{caption}
\usepackage{authblk}
\usepackage[super,comma,sort&compress]{natbib}
\usepackage{xurl}
\usepackage[colorlinks=true,allcolors=blue]{hyperref}
\DeclareUrlCommand\codeurl{}
\newcommand{\addtabletext}[1]{{\footnotesize#1}}

\title{Beyond Energies and Forces: Latent Representations of Foundation Interatomic Potentials}
\author[a,b,\textdagger,*]{Liping Liu}
\author[a,b,\textdagger]{Pranoy Ray}
\author[a]{Andrea Dar\`u}
\author[c,*]{Hongliang Xin}
\author[a,b,*]{Laura Gagliardi}
\affil[a]{Department of Chemistry, University of Chicago, Chicago, IL 60637, United States}
\affil[b]{Pritzker School of Molecular Engineering, University of Chicago, Chicago, IL 60637, United States}
\affil[c]{Department of Chemical Engineering, Virginia Polytechnic Institute and State University, Blacksburg, VA 24060, United States}
\date{}

\begin{document}
\maketitle
\begin{NoHyper}\renewcommand{\thefootnote}{}%
\footnotetext{\textsuperscript{\textdagger}L.L. and P.R. contributed equally to this work.}%
\footnotetext{\textsuperscript{*}To whom correspondence may be addressed. Email: lipingliu@uchicago.edu, hxin@vt.edu, or lgagliardi@uchicago.edu.}\end{NoHyper}

\begin{abstract}
What do foundation machine-learned interatomic potentials learn beyond energies and forces? Here we investigate whether the information contained in these models can be used to predict properties for which they were not explicitly trained. We extract atomic embeddings from the energy prediction head of the Universal Model for Atoms (UMA) and use them to construct representations of molecules and materials without retraining the foundation model. Using a common strategy, we predict adsorption energies on metal surfaces, relaxed energies of high-entropy oxides, formation energies and bulk moduli of high-entropy alloys, and electronic properties and bond dissociation energies of fluorinated molecules. We also show that these representations complement conventional chemical and structural descriptors for predicting methane uptake in metal–organic frameworks. The resulting models achieve accuracy comparable to or better than that of models developed specifically for these systems. For high-entropy alloys, accurate predictions across thousands of compositions are obtained using only 100 training structures. Furthermore, distances between latent representations allow us to select representative training structures before their target properties are known, often improving prediction accuracy relative to random selection. These results demonstrate that the chemical information learned by foundation interatomic potentials can be reused to predict diverse properties and guide the selection of structures for subsequent calculations, reducing the need for both property-specific representations and additional reference data.
\end{abstract}

\medskip

Machine learning (ML) surrogate models have become a standard tool for the design and screening of chemicals and materials, from molecules\cite{GomezBombarelli2016OLED,StriethKalthoff2024Laser} and porous and soft materials\cite{Gurnani2024Dielectrics,Moosavi2022HeatCapacity,Daru2026-xq,Zhang2025COF} to alloys and oxides\cite{Merchant2023GNoME,Rao2022HEA,barry_data-driven_2026,Zhu2026JACS}. Their targets range from intrinsic properties to functionalities such as the degradation of per- and polyfluoroalkyl substances (PFAS)\cite{Raza2019PFAS,Ray2026PFAS,ray_unraveling_2026} and electrocatalytic activity\cite{Zhong2020CO2,Pillai2023aor,Zhu2026JACS}. Their predictive accuracy, however, depends strongly on the descriptors used to represent the chemical systems\cite{Ghiringhelli2015Descriptor}.
Many descriptors (e.g. d-band center) are designed for specific classes of materials or properties, limiting their transferability and requiring new feature engineering for each application\cite{Ghiringhelli2015Descriptor,Ward2016Magpie,ward_matminer_2018,Hammer1995dband,Wang2021TinNet,Ouyang2018SISSO}. 
More general structural descriptors, such as the smooth overlap of atomic positions
(SOAP)\cite{Bartok2013SOAP,De2016SOAPREMatch} and spatial correlations of a pseudo-electron density\cite{Ray2026Manifolds,Ray2026PFAS}, can describe a broader range of systems, but may be computationally demanding or sensitive to the choice of parameters\cite{Musil2018MolCrystals, Musil2021ChemRev}. Graph neural networks (GNNs)\cite{Xie2018CGCNN,Choudhary2021ALIGNN} 
can learn representations directly from atomic structures, but typically require substantial amounts of labeled data\cite{Dunn2020Matbench}. 
Moreover, when representations are learned separately for each dataset, selecting informative structures for training becomes challenging. Active learning can reduce the number of required calculations\cite{Lookman2019AL,Zhong2020CO2,Rao2022HEA,Noh2024Electrolyte,Zhu2026JACS},
but its effectiveness depends on the quality of the representation and the reliability of uncertainty estimates, particularly when only limited training data are available\cite{Hacohen2022Budget,Chen2022ColdStart}.

Foundation machine-learned interatomic potentials (MLIPs) offer a promising alternative. Models such as MACE\cite{Batatia2025MACEMP}, Orb\cite{Neumann2024Orb,Rhodes2025Orbv3}, and the Universal Models for Atoms (UMA)\cite{Wood2025UMA} are trained on extensive density functional theory (DFT) datasets covering diverse chemical environments. UMA, for example, has been trained on approximately half a billion structures, including catalytic surfaces, inorganic materials, molecules, molecular crystals, and reticular frameworks\cite{Wood2025UMA, Chanussot2021OC20,BarrosoLuque2024OMat24,Levine2025OMol25,Sriram2025ODAC25,Gharakhanyan2026OMC25}. Beyond predicting energies and forces, these models learn latent representations that encode information about atomic environments and chemical interactions. Such representations can be extracted without retraining the foundation model and used as descriptors for other properties. Previous studies have demonstrated their potential for reducing the amount of training data required for interatomic potentials\cite{Radova2025FrozenTL,Novelli2025franken,VargaUmbrich2026PretrainedAL} and predicting molecular and bulk properties\cite{Alvi2026SurrogateGated, Alekseev2026-ar, Banjafar2026-sq, Witman2026TLDefects, Stepurko2026Decodable}. However, it remains unclear how transferable these representations are across different classes of materials and diverse properties, and whether they can provide a general framework for selecting informative training structures.

Here, we investigate these questions using latent embeddings extracted from pretrained UMA models as material representations. We employ a common extraction strategy based on atomic embeddings from the energy prediction head, which are pooled to describe the relevant chemical environments. We examine five systems, spanning metal surfaces, high-entropy oxides (HEOs), metal--organic frameworks (MOFs), refractory high-entropy alloys (RHEAs), and fluorinated molecules (PFAS). The target properties include adsorption energies, relaxed total energies, formation energies, methane uptake, mechanical properties, and molecular electronic properties. We show that these latent representations can be used to construct accurate surrogate models without retraining the foundation potential, with performance comparable to or better than that of published purpose-built models. The same representations can be reused to predict different properties and can complement conventional chemically motivated descriptors. We further demonstrate that the fixed latent representation space can guide the selection of training structures before their properties are known, reducing the amount of labeled data needed to achieve accurate predictions. These results establish a transferable strategy for combining foundation MLIPs with lightweight surrogate models and data-efficient sampling, providing a practical approach to accelerating material design and screening.

\section*{Results}\label{sec:results}

\subsection*{Latent representations from a frozen foundation potential}\label{sec:res-workflow}

\begin{figure}[tbp]
\centering
\includegraphics[width=\textwidth]{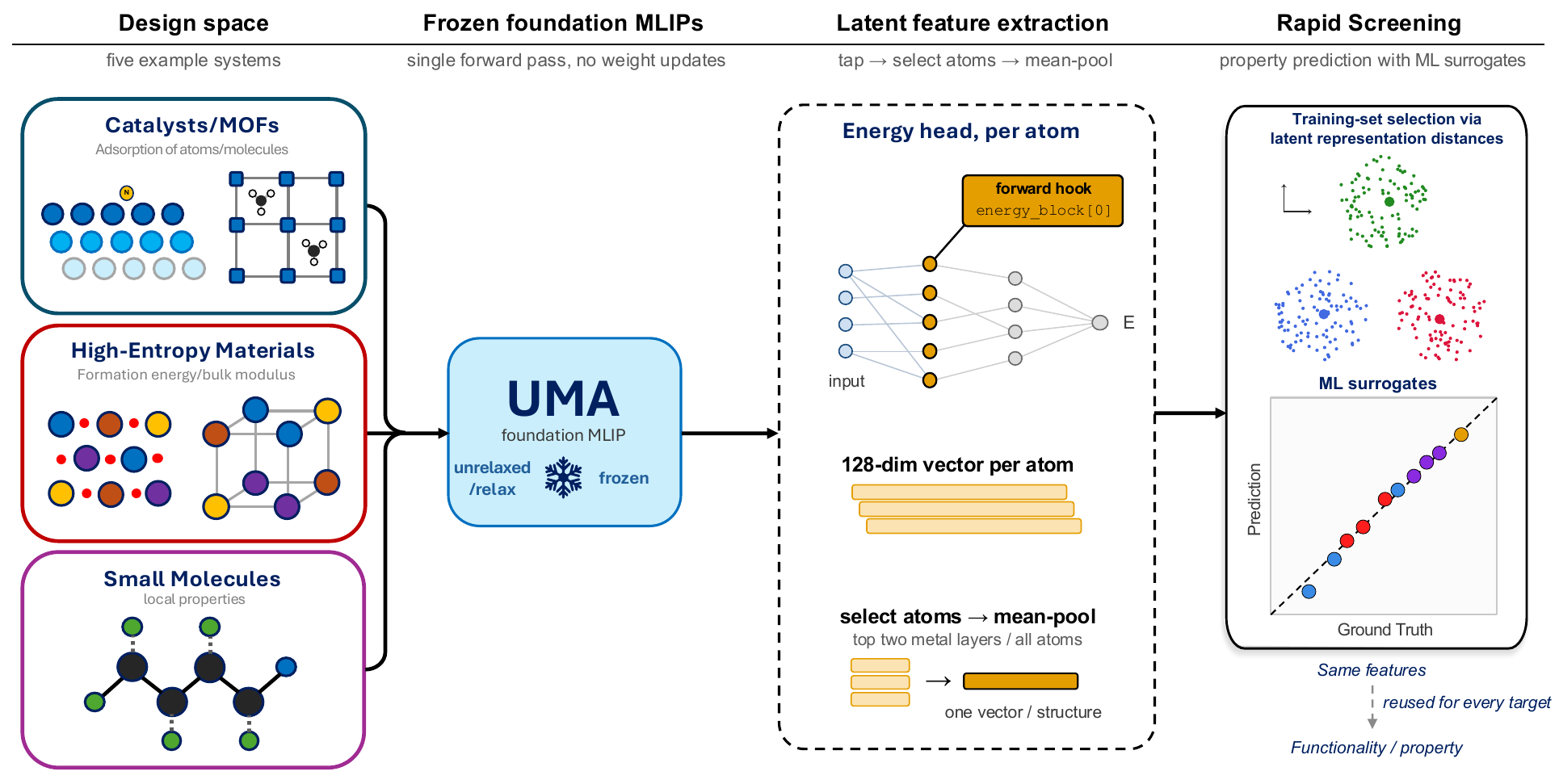}
\caption{\textbf{Latent representation from a frozen foundation interatomic potential.}
One extraction recipe is applied to five systems in three classes (left): N adsorption on Pt$_3M$(100) surfaces and CH$_4$ uptake in metal--organic frameworks (MOFs); high-entropy oxides (HEOs) and refractory high-entropy alloys; and fluorinated molecules (PFAS). Distances in this fixed representation space can be used to select training sets for ML surrogates, and the same features are reused for every target of a dataset.}
\label{fig:workflow}
\end{figure}

Fig.~\ref{fig:workflow} summarizes our approach for extracting latent representations from pretrained UMA models and using them to predict materials properties. 
For each system, we use the UMA task head appropriate to its chemistry: \texttt{oc20} for the Pt$_3M$ surfaces, \texttt{oc22} for the HEOs, \texttt{odac} for the MOFs, \texttt{omat} for the RHEAs, and \texttt{omol} for the PFAS molecules. The features are extracted from the initial, unrelaxed structures for Pt$_3M$ surfaces, HEOs, and MOFs (as done in the corresponding original manuscripts\cite{Pillai2023aor, Daru2026-xq, Zhu2026JACS}), and from relaxed structures for RHEAs and PFAS. 

Without modifying the pretrained model, we extract a 128-dimensional embedding vector for each atom from the first layer of the energy prediction head. These atomic features are then averaged over selected atoms to obtain a fixed-length representation of each structure. For HEOs, MOFs, RHEAs, and PFAS, the averaging includes all atoms. For Pt$_3M$ surfaces, the topmost and subsurface metal layers are averaged separately, and the resulting vectors are concatenated to retain the information of both layers.

The resulting latent representations are used as inputs to lightweight ML models for predicting different materials properties. Because the representations are independent of the target property labels, they can also be used to select informative training structures before the corresponding calculations are performed. In particular, clustering and distance-based sampling can identify representative structures across the latent representation space, reducing the amount of training data required. The same representations can subsequently be reused to predict multiple properties without retraining the foundation model.

To examine the information contained in these latent representations, we first projected the latent representations of all five systems, all extracted with the UMA-\texttt{omat}, into two dimensions by principal component analysis (PCA) followed by t-distributed stochastic neighbor embedding (t-SNE)\cite{vanderMaaten2008tSNE}. The structures separate into distinct groups according to material system, and 98.9\% of the ten nearest neighbors of each structure belong to the same system (\textit{SI Appendix}, Fig.~S1). Thus, the latent representations distinguish chemically different materials without any property-specific training. We then performed PCA for each dataset separately (\textit{SI Appendix}, Figs.~S4, S10, S13 and S17). The first two principal components explain 59--60\% of the variance for the Pt$_3M$(100) surfaces, 68\% for the HEOs, 67\% for the MOFs, 76\% and 82\% for the four- and seven-component RHEAs, and 61\% for PFAS. The targets vary systematically across the projections for the surfaces and for the RHEAs (\textit{SI Appendix}, Figs.~S4 and S17); the HEOs form two separated clusters, and the energy varies along the first principal component (\textit{SI Appendix}, Fig.~S10). For the MOFs and PFAS, the trends are less clearly defined, consistent with their lower prediction accuracy (\textit{SI Appendix}, Figs.~S13 and S17). Although these projections provide only a qualitative picture, they illustrate how the latent representations organize chemically diverse structures and motivate their use for property prediction and training-set selection.

\subsection*{N binding on Pt$_3M$(100)}\label{sec:res-pt3m}

We first investigated whether latent representations extracted from bare metal surfaces can predict adsorption energies without explicitly including the adsorbate. We consider *N binding at bridge and hollow sites on Pt$_3M$(100) alloys, two descriptors previously used to guide the design of catalysts for electrochemical ammonia oxidation\cite{Pillai2023aor}. The dataset contains 510 bridge-site and 375 hollow-site *N binding energies associated with 505 distinct bare surfaces. For each surface, the latent representations of the topmost (L1) and subsurface (L2) metal layers are averaged separately and concatenated into a 256-dimensional descriptor. Gaussian process regression (GPR) models are trained independently for the two adsorption sites, with data splits grouped by surface identity.

\begin{figure}[tbp]
\centering
\includegraphics[width=0.9\textwidth]{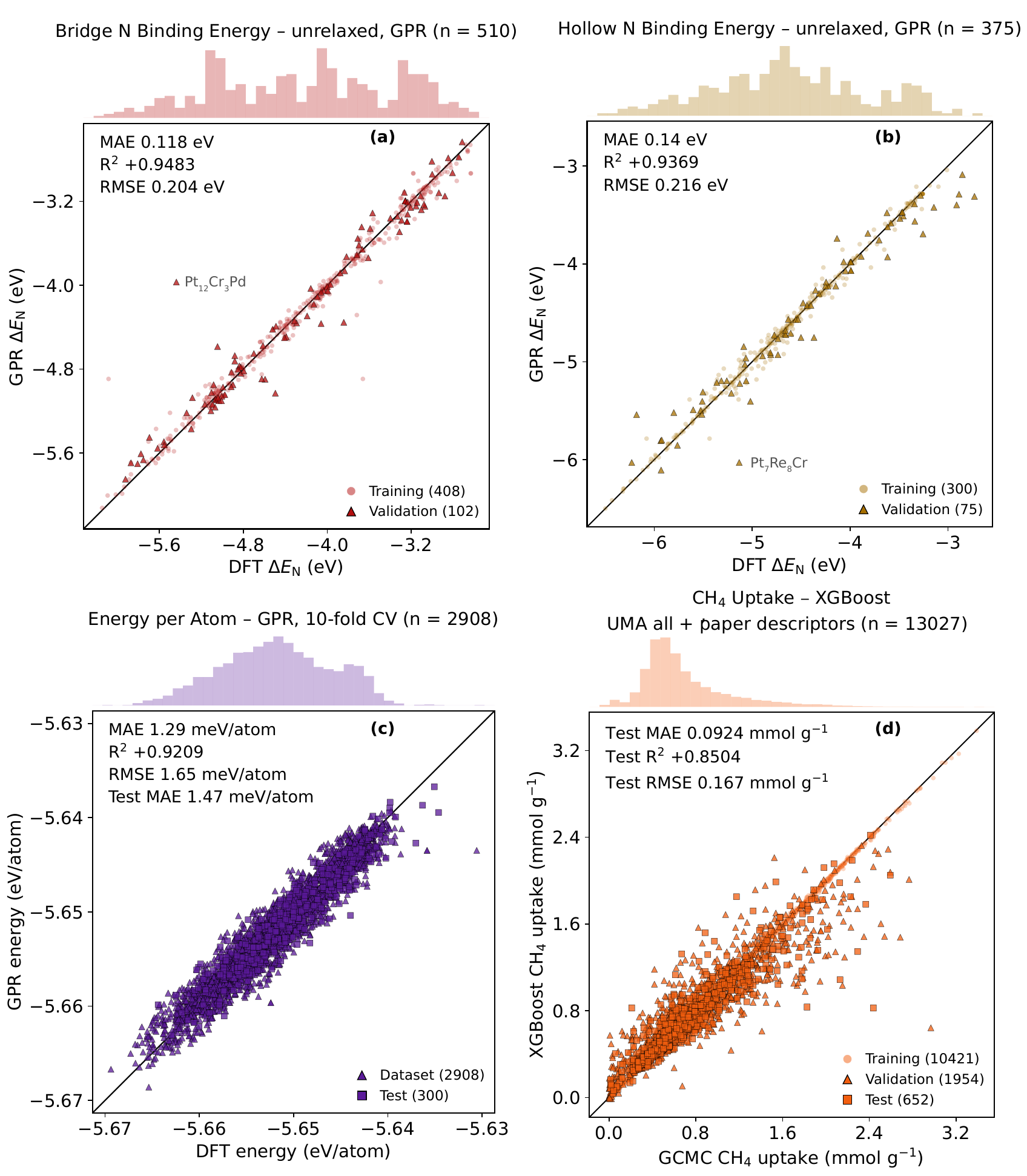}
\caption{\textbf{The prediction of materials' functionality using latent representations.} a, b, *N binding energy on Pt$_3M$(100). GPR predictions against DFT for bridge (left, $n = 510$) and hollow (right, $n = 375$) sites, with the distribution of DFT values above each panel. Representations are the UMA (\texttt{oc20}, \texttt{energy\_block[0]}) latent vectors of the unrelaxed bare surface, mean-pooled separately over the topmost (L1) and subsurface (L2) metal layers and concatenated (256 dimensions). Circles: training; triangles: validation, from a single 80/20 split grouped by surface. The largest validation error at each site is labeled. c, Relaxed energy per atom of HEOs: GPR out-of-fold predictions from 10-fold cross-validation for the 2,908 dataset structures (triangles) and the mean of the ten fold models for the 300-structure test set of the source study (squares). Axes in eV/atom; errors in meV/atom (MAE, $R^2$ and RMSE refer to the 2,908 structures). d, CH$_4$ uptake in MOFs (mmol~g$^{-1}$): XGBoost on the latent representations and the paper descriptors (Zeo++ and Mordred descriptors of the source study), random 80:15:5 split of the source study (circles, training; triangles, validation; squares, test, 652 structures).}
\label{fig:functional}
\end{figure}

Using representations extracted from the unrelaxed bare surfaces, GPR predicts *N binding energies with mean absolute errors (MAEs) of 0.118 and 0.140 eV for the bridge and hollow sites, respectively, corresponding to $R^2$ values of 0.948 and 0.937 (Fig.~\ref{fig:functional}a,b and Table~\ref{tab:surface}). Similar accuracies are obtained with five-fold cross-validation (MAEs of 0.115 and 0.133 eV), demonstrating the robustness of the predictions. GPR also outperforms XGBoost and random forest models using the same descriptors (Table~\ref{tab:surface} and \textit{SI Appendix}, Section~S2).

We next examine how the predicted adsorption energies depend on the structural information retained in the latent representations. Using UMA-relaxed rather than unrelaxed surfaces, or extracting representations from different layers of the energy prediction head, produces only modest changes in accuracy (\textit{SI Appendix}, Figs.~S5 and S6). In contrast, L2 contains information that L1 alone does not. Removing L2 from the descriptors raises the MAE of the 80/20 split from 0.118 to 0.135~eV at the bridge site and from 0.140 to 0.150~eV at the hollow site (\textit{SI Appendix}, Fig.~S7); in 5-fold cross-validation, the increase is 0.021 and 0.013~eV, respectively (\textit{SI Appendix}, Fig.~S5). Finally, we replaced the \texttt{oc20} task head with \texttt{omat}, \texttt{odac} and \texttt{omol}, keeping all other settings fixed (\textit{SI Appendix}, Table~S4). Although the resulting features differ substantially, the validation MAE changes by at most about 0.02~eV: \texttt{oc20} remains among the most accurate at the bridge site (validation MAE 0.118~eV), whereas \texttt{omat} reduces the hollow-site MAE from 0.140 to 0.119~eV, a gain confirmed by 5-fold cross-validation. This robustness is expected, because all task heads share a single energy prediction head; the task head only conditions the backbone, so each task head encodes the same structural information.

Finally, we investigate whether the latent representation space can guide the selection of training structures. For hollow-site adsorption, selecting 200 structures by $k$-means clustering reduces the MAE to 0.094 eV, compared with 0.146 eV for random selection at the same training-set size. For bridge-site adsorption, the corresponding MAE is 0.118 eV, comparable to that obtained with the larger training set. Across the training-set sizes investigated, $k$-means generally provides the most consistent performance (\textit{SI Appendix}, Fig.~S8). The hollow-site accuracy (0.094 eV) approaches that of the previously reported, purpose-built GNN (0.086 eV)\cite{Pillai2023aor}, while requiring only a lightweight regression model. These results demonstrate that latent representations of bare metal surfaces provide informative descriptors of adsorption energetics and can support data-efficient training of surrogate models.

\begin{table}[tbp]
\centering

\caption{\textbf{Regressor comparison on the unrelaxed bare surfaces, standard 80/20 split.} Same split and models as \textit{SI Appendix}, Fig.~S2; metrics on the validation rows (training MAE for reference). Split was grouped by surface. XGBoost and RF hyperparameters were tuned in an inner grouped 3-fold split of the training rows.} \label{tab:surface}
\begin{tabular}{llccccc}
\toprule
Site (train/val) & Model & MAE (eV) & RMSE (eV) & $R^2$ & Train MAE (eV) \\
\midrule
\multirow{3}{*}{Bridge (408/102)} & GPR & \textbf{0.118} & \textbf{0.204} & \textbf{0.948} & 0.057 \\
 & XGBoost & 0.172 & 0.314 & 0.878 & 0.012 \\
 & RF & 0.180 & 0.298 & 0.890 & 0.064 \\
\midrule
\multirow{3}{*}{Hollow (300/75)} & GPR & \textbf{0.140} & \textbf{0.216} & \textbf{0.937} & 0.043 \\
 & XGBoost & 0.187 & 0.245 & 0.919 & 0.048 \\
 & RF & 0.190 & 0.253 & 0.914 & 0.081 \\
\bottomrule
\end{tabular}
\end{table}

\subsection*{From surfaces to functional materials: oxides and reticular frameworks}\label{sec:res-functional}

We next investigate whether the same recipe can be applied to properties of more complex materials, considering high-entropy oxides (HEOs) and methane uptake in metal--organic frameworks (MOFs). These systems present different challenges: HEOs exhibit substantial compositional and configurational diversity, whereas the uptake of methane in MOFs depends on both the chemical composition and the pore environment. In both cases, latent representations are extracted from the initial, unrelaxed structures, allowing us to predict properties of the relaxed or equilibrium systems without performing geometry optimizations.

For HEOs, we consider 2,908 structures containing 130--132 atoms, with DFT energies calculated for relaxed geometries\cite{Zhu2026JACS}, which were computed with DFT settings similar to those of the \texttt{oc22} dataset\cite{Tran2023-oc22}. Direct UMA-\texttt{oc22} predictions from the unrelaxed geometries yield a mean absolute error (MAE) of 20.5 meV/atom on the independent test set of 300 structures. Relaxing the structures with UMA reduces the MAE to 3.41 meV/atom, but requires an additional geometry optimization. In contrast, Gaussian process regression (GPR) using latent representations extracted from the unrelaxed structures achieves a test MAE of 1.47 meV/atom (Table~\ref{tab:functional}, Fig.~\ref{fig:functional}c; \textit{SI Appendix}, Section~S3), approaching the accuracy of the purpose-built GNN reported in ref~\cite{Zhu2026JACS} (1.22 meV/atom). Thus, the latent representations contain information that can be used to predict relaxed energies more accurately than direct UMA-\texttt{oc22} calculations, without explicitly relaxing the structures.

We then consider methane uptake in MOFs, using a dataset of 13,027 structures with adsorption capacities from grand-canonical Monte Carlo simulations at 298~K and 1~bar\cite{Daru2026-xq}. Latent representations alone provide moderate predictive accuracy, with $R^2$ values of 0.63 and 0.67 using GPR and XGBoost, respectively. Combining these representations with conventional pore descriptors (Zeo++ in the source paper\cite{Daru2026-xq}) substantially improves the predictions, increasing $R^2$ to 0.80 and 0.82. The best performance is obtained by combining the latent representations with both pore and linker descriptors from the source paper\cite{Daru2026-xq}, yielding $R^2=0.850$ and MAE $=0.092$~mmol~g$^{-1}$ with XGBoost (Table~\ref{tab:functional}, Fig.~\ref{fig:functional}d), surpassing the reported $R^2=0.821$ and MAE $=0.100$~mmol~g$^{-1}$. These results indicate that the latent representations capture adsorption-relevant information that complements conventional descriptors that explicitly characterize pore geometry and linker chemistry.

Finally, we examine the effect of training-set selection on prediction accuracy. For HEOs, selecting 1,000 structures by active learning yields an MAE of 1.40 meV/atom, close to that obtained using 2,326 training structures (\textit{SI Appendix}, Fig.~S11). For MOFs, the prediction error continues to decrease as the training set grows to 8,000 structures, and $k$-means clustering outperforms random selection at every training-set size (\textit{SI Appendix}, Fig.~S14 and \textit{SI Appendix}, Table~S8). With 8,000 structures selected by $k$-means, XGBoost on the latent representations alone reaches an MAE of 0.104~mmol~g$^{-1}$, comparable to the source study (0.100~mmol~g$^{-1}$)\cite{Daru2026-xq}. The MAE of the best model reaches 0.058~mmol~g$^{-1}$, about 40\% below the published value (\textit{SI Appendix}, Table~S8). The higher data requirements for MOFs may reflect the complexity of adsorption, which requires both structural and chemical information not fully captured by the latent representations. Specifically, only 1.6\% of MOFs from the database\cite{Daru2026-xq} exhibit methane uptakes above 2 mmol~g$^{-1}$; such structures are mainly hypothetical, with only one such framework validated experimentally\cite{cuatc}. This limits the representation of high-uptake materials in the training data. These results demonstrate that latent representations can provide accurate descriptors for complex materials, either alone or, more effectively, in combination with chemically motivated descriptors, while enabling more efficient selection of training structures.

\begin{table}[tbp]
\centering
\caption{\textbf{Prediction accuracy for functional materials.} For the HEOs, the MAE (meV/atom) is evaluated on the 300-structure test set of the source study, and the GPR prediction is the mean of ten models from 10-fold cross-validation grouped by geometry. For the MOFs, the target is CH$_4$ uptake (mmol~g$^{-1}$). GPR is evaluated on a held-out 20\% split grouped by framework, while XGBoost is evaluated on the 652-structure test set of the random 80:15:5 split of the source study. Paper descriptors denotes the Zeo++ and Mordred descriptors of the source study.}\label{tab:functional}
\begin{tabular}{@{}lllcc@{}}
\toprule
System & Model & Descriptors & MAE & $R^2$ \\
\midrule
HEO & UMA direct (unrelaxed) & --- & 20.5 & $<0$ \\
 & UMA relaxed (relaxed) & --- & 3.41 & 0.437 \\
 & GPR (10-fold ensemble) & Latent representations & 1.47 & 0.887 \\
 & GNN of ref.~\citenum{Zhu2026JACS} & --- & \textbf{1.22} & \textbf{0.921} \\
\midrule
MOF & GPR & Latent representations & 0.156 & 0.627 \\
 & GPR & Latent representations + Zeo++ & 0.107 & 0.796 \\
 & XGBoost & Latent representations & 0.155 & 0.674 \\
 & XGBoost & Latent representations + Zeo++ & 0.104 & 0.822 \\
 & XGBoost & Latent representations + paper descriptors & \textbf{0.092} & \textbf{0.850} \\
 & XGBoost of ref.~\citenum{Daru2026-xq} & Paper descriptors & 0.100 & 0.821 \\
\bottomrule
\end{tabular}
\end{table}

\subsection*{Data-efficient prediction of RHEA properties}\label{sec:res-rhea}

We next investigate the amount of training data required to predict the properties of refractory high-entropy alloys (RHEAs), for which the large compositional and configurational spaces make systematic exploration with DFT particularly challenging. We consider two datasets from ref.~\citenum{Ray2026Manifolds}: $\mathcal{D}_4$, comprising 6,545 special quasirandom structures (SQS)\cite{Zunger1990SQS} in the Al--Nb--Ti--Zr system, with bulk moduli and formation energies, and $\mathcal{D}_7$, comprising 12,012 SQS in the Mo--Nb--Ta--Ti--V--W--Zr system, with bulk moduli. For each training-set size $n$, we train a GPR model on $n$ randomly selected structures and evaluate its performance on the remaining $N-n$ structures. We tested $n$ from 10 to 1,000.

\begin{figure}[tbp]
\centering
\includegraphics[width=0.8\textwidth]{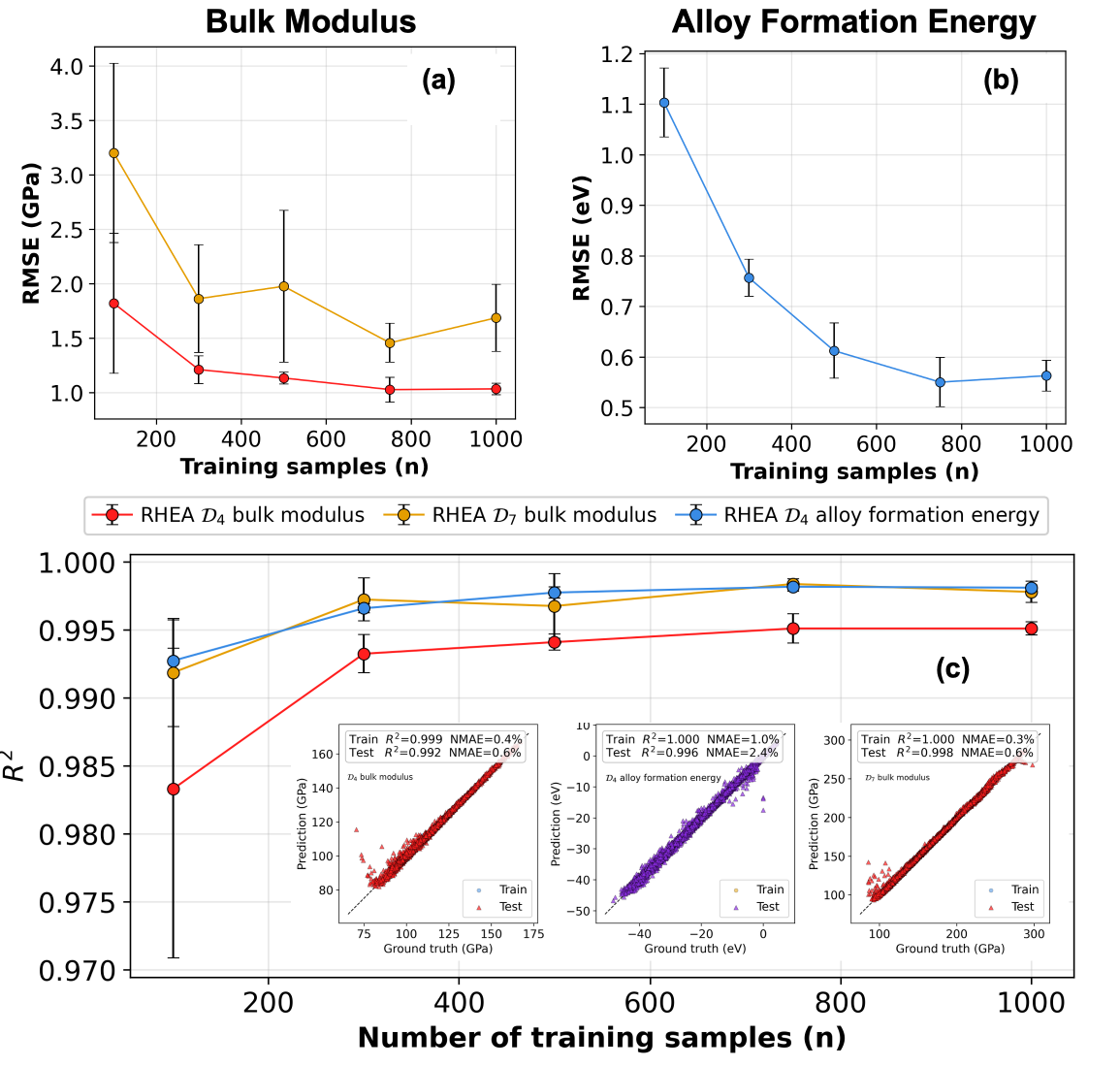}
\caption{\textbf{Data-efficient prediction of disordered-alloy properties.}
\textbf{a},~\textbf{b}, Test RMSE versus training size $n$; each point is the
mean over five random draws and the error bar is one standard deviation.
\textbf{a}, Bulk modulus for the four-component ($\mathcal{D}_4$, red) and
seven-component ($\mathcal{D}_7$, orange) alloys, overlaid. \textbf{b},
$\mathcal{D}_4$ alloy formation energy (blue). \textbf{c}, Test $R^2$ versus
$n$ for all three targets on a common axis, with parity plots of prediction
against ground truth for the three targets at $n = 300$ inset. All three targets
exceed $R^2 = 0.99$ by $n = 300$, and $\mathcal{D}_7$ bulk modulus is learned
as accurately as the smaller $\mathcal{D}_4$ space despite its larger size and
higher component count. The test
set is every structure not drawn for training.}\label{fig:rhea}
\end{figure}

Fig.~\ref{fig:rhea} and Table~\ref{tab:summary} show the results.
Using only 100 training structures (one random draw, seed 42), corresponding to 1.5\% of $\mathcal{D}_4$ and 0.8\% of $\mathcal{D}_7$, we obtain $R^2$ values of 0.993 for the bulk modulus and formation energy of $\mathcal{D}_4$ and 0.997 for the bulk modulus of $\mathcal{D}_7$ (Fig.~\ref{fig:rhea} and Table~\ref{tab:summary}). The corresponding MAEs are 0.79 GPa, 0.74 eV/cell, and 1.22 GPa, respectively. Increasing the training set to 1,000 structures further reduces these errors to 0.61 GPa, 0.35 eV/cell, and 0.79 GPa, respectively (\textit{SI Appendix}, Table~S9). Despite its larger compositional space and greater number of constituent elements, the seven-component system achieves predictive accuracy comparable to that of the four-component system at the same training-set size. Five independent random selections at each training-set size confirm the robustness of these trends (Fig.~\ref{fig:rhea} and \textit{SI Appendix}, Figs.~S18 and S19).

At small training-set sizes, the model underestimates bulk moduli above approximately 270 GPa for W-, Mo-, and Ta-rich compositions, which are sparsely represented in $\mathcal{D}_7$. This systematic deviation decreases as the training set grows and is absent for the random 80/20 split (\textit{SI Appendix}, Fig.~S16), illustrating the importance of adequately sampling less populated regions of the compositional space.

Compared with the purpose-built pseudo-density descriptor of ref.~\citenum{Ray2026Manifolds}, the UMA latent representations yield more accurate predictions for the conventional 80/20 split of $\mathcal{D}_4$ (Table~\ref{tab:summary}), although the pseudo-density descriptor performs better in the limit of very small training sets (Table~\ref{tab:lowdata}). The advantage of the latent representations is that they require no descriptor development specific to the alloy system and that the same representation can be used to predict both mechanical and energetic properties. These results demonstrate that pretrained latent representations enable accurate interpolation across large compositional spaces with a limited number of reference calculations.

\begin{table}[tbp]
\caption{\textbf{Low-data accuracy on $\mathcal{D}_4$ by descriptor class.} GPR with AL on the full $\mathcal{D}_4$ pool, tested on all remaining structures. Values other than this work are from ref.~\citenum{Ray2026Manifolds}, where the composition-only descriptor (MAGPIE\cite{Ward2016Magpie}, three principal components) and the pseudo-density were run in an identical pipeline. NMAE $= 100\,\% \times \mathrm{MAE}/|\bar{y}|$ for all rows (Methods), with $|\bar{y}| = 110.70$~GPa (bulk modulus) and 20.31~eV/cell (formation energy); ref.~\citenum{Ray2026Manifolds} normalizes by the target range, so its NMAE values were recomputed on this basis. ---, not reported.}\label{tab:lowdata}
\footnotesize
\begin{tabular*}{\textwidth}{@{\extracolsep\fill}llrccc@{}}
\toprule
Target & Descriptor & $n_\text{train}$ & MAE & NMAE (\%) & $R^2$ \\
\midrule
Bulk modulus & Composition (MAGPIE) & 30 & $>1.93$\textsuperscript{b} & $>1.75$ & --- \\
(GPa) & Converged charge density & $\approx$26 & $\approx1.93$\textsuperscript{b} & $\approx1.75$ & --- \\
 & Pseudo-density & 10 & 1.50 & 1.35 & 0.98 \\
 & Pseudo-density, cross-composition\textsuperscript{a} & 30 & 2.31\textsuperscript{b} & 2.09 & 0.808 \\
 & Latent representations (this work) & 10 & 3.86 & 3.49 & 0.893 \\
 & Latent representations (this work) & 30 & 2.00 & 1.81 & 0.969 \\
\midrule
Alloy formation energy & Pseudo-density & 18 & 1.19 & 5.86 & 0.99 \\
(eV/cell) & Latent representations (this work) & 18 & 2.77 & 13.64 & 0.916 \\
 & Latent representations (this work) & 100 & 0.83 & 4.09 & 0.995 \\
\bottomrule
\end{tabular*}
\addtabletext{\textsuperscript{a}Trained on Al+Nb-rich compositions, tested on the disjoint Ti+Zr-rich subset.}\par
\addtabletext{\textsuperscript{b}Derived from the published NMAE (MAE/range) with the $\mathcal{D}_4$ bulk-modulus range of 96.69~GPa.}\par
\end{table}

\subsection*{Training set selection in a fixed latent space}\label{sec:res-sampling}

\begin{figure}[tbp]
\centering
\includegraphics[width=\textwidth]{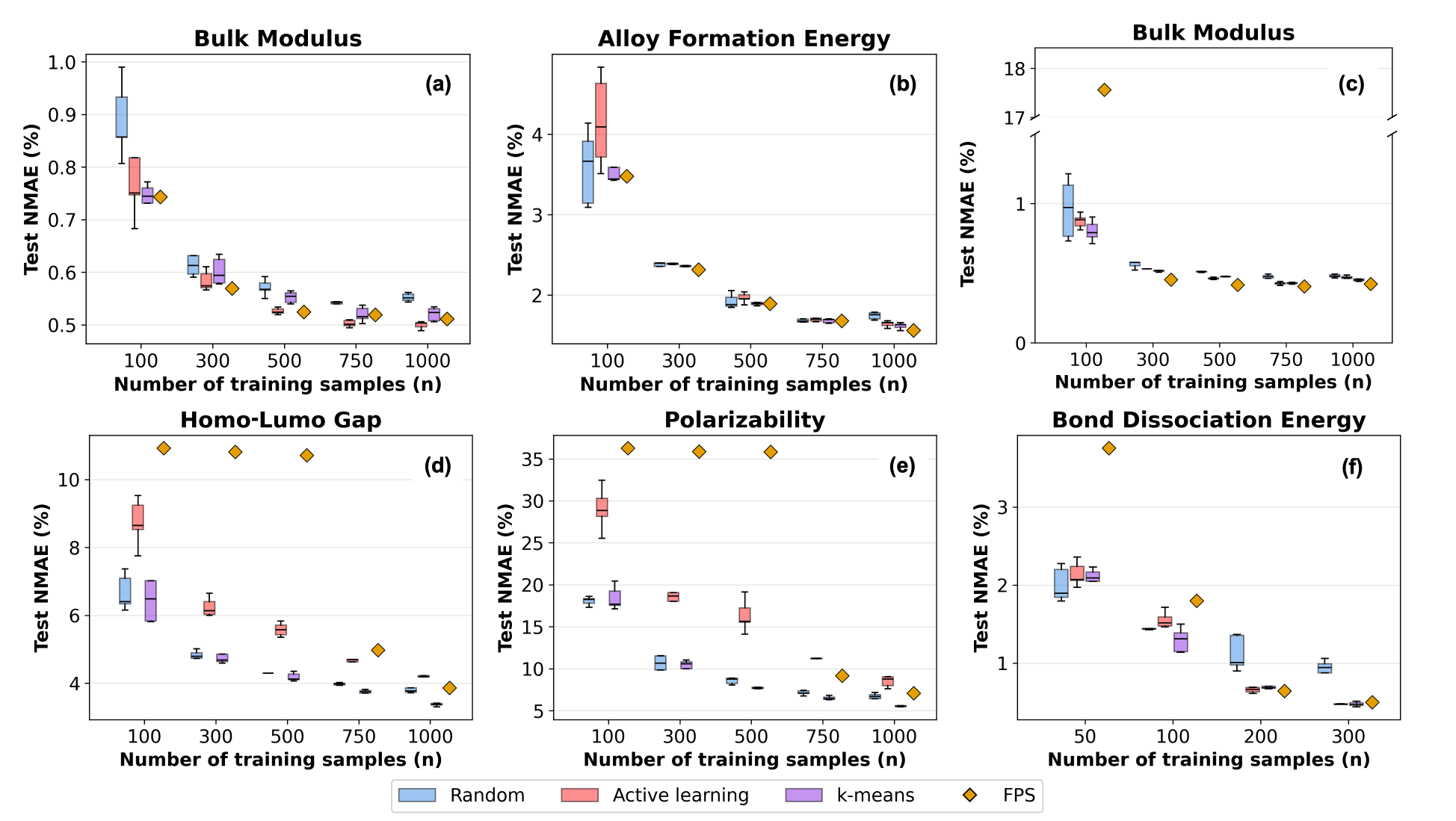}
\caption{\textbf{Training-set selection for RHEA and PFAS in a fixed latent representation space.} Test NMAE
versus training size for random selection, uncertainty-driven active learning
(AL), farthest-point sampling (FPS), and $k$-means. Random, AL and $k$-means are
drawn as boxes over five repeats, while FPS is deterministic and shown as a single
marker. \textbf{a}--\textbf{c}, Disordered alloys: \textbf{a}, $\mathcal{D}_4$
bulk modulus; \textbf{b}, $\mathcal{D}_4$ alloy formation energy; \textbf{c},
$\mathcal{D}_7$ bulk modulus, on a broken vertical axis that retains the FPS
outlier at $n = 100$ ($\approx$17.6\%). \textbf{d}--\textbf{f}, Small molecules:
\textbf{d}, HOMO--LUMO gap; \textbf{e}, polarizability; \textbf{f}, bond
dissociation energy. The molecular splits are grouped on geometry so that
duplicate structures never straddle the train--test boundary. A single legend
applies to all panels. The four strategies converge as $n$ grows, so the choice
of strategy matters mainly at the smallest budgets, where $k$-means is the most
consistent across targets.}\label{fig:sampling}
\end{figure}

An important advantage of pretrained latent representations is that they can be obtained for an entire design space before the target properties are known. We investigate whether these representations can guide the selection of informative training structures by comparing four strategies: random selection, uncertainty-driven active learning (AL), farthest-point sampling (FPS), and $k$-means clustering. While AL requires property labels at each iteration, FPS and $k$-means rely exclusively on distances in the latent representation space and can therefore be used before reference calculations. Each stochastic strategy is repeated five times at each training-set size. Fig.~\ref{fig:sampling} and \textit{SI Appendix}, Tables~S11 and S14 summarize the performance of these strategies for the three RHEA and three PFAS properties.

For the RHEAs, the choice of sampling strategy primarily affects prediction accuracy at small training-set sizes. With 100 training structures, $k$-means reduces the prediction errors relative to random selection for all three properties. FPS and AL also improve predictions in several cases, although their performance is less consistent. In particular, FPS yields a substantially larger normalized mean absolute error (NMAE) for the bulk modulus of the seven-component alloys (17.6\% compared with 0.97\% for random selection), despite performing well at larger training-set sizes. Beyond approximately 300 training structures, the differences among the four strategies become small, suggesting that the relevant regions of the alloy representation space are adequately sampled.

The choice of sampling strategy also has a pronounced effect on the prediction of molecular properties. We consider a dataset of 13,117 per- and polyfluoroalkyl substances (PFAS) compiled by Ray et al.\cite{Ray2026PFAS}, of which 13,115 yield latent representations. The same 128-dimensional representation of each molecule is used to predict three properties: the HOMO--LUMO gap and static polarizability calculated at the PM6 level (6,923 molecules each), and the C--F bond dissociation energy (BDE) calculated at the B3LYP/def2-SV(P) level on PM6 geometries (509 molecules). For the HOMO--LUMO gap and polarizability of PFAS molecules, AL and FPS generally perform poorly at small training-set sizes. Both strategies tend to select structures in sparsely populated regions of the representation space, potentially at the expense of representing more densely populated regions. In contrast, $k$-means selects representative structures from different regions of the representation space and consistently improves predictions relative to random selection for training sets containing 300 or more structures. With 1,000 training structures, $k$-means reduces the NMAE from 3.63\% to 3.46\% for the HOMO--LUMO gap and from 6.45\% to 5.71\% for polarizability. For C--F bond dissociation energies, both AL and $k$-means improve predictions across all training-set sizes investigated.

Across the six properties considered, $k$-means provides the most consistent performance, although its advantage over random selection depends on the target property and training-set size. Because each strategy is evaluated on the structures remaining after training-set selection, the test sets are not identical, and differences in prediction errors may partly reflect differences in their distributions. Nevertheless, these results suggest that representative sampling of a pretrained latent space provides an effective starting point for constructing surrogate models. An attractive aspect of this approach is that training structures can be selected independently of the target property labels, allowing reference calculations to be performed in parallel and the same latent representations to be reused for multiple properties.

\subsection*{One embedding, several molecular properties}\label{sec:res-pfas}

We next investigate whether a single molecular representation can be used to predict properties that probe different aspects of electronic structure. With 1,000 training molecules, GPR yields test $R^2$ values of 0.943 for polarizability and 0.828 for the HOMO--LUMO gap, with MAEs of 8.19 Bohr$^3$ and 0.38 eV, respectively. For BDE, an $R^2$ of 0.816 and an MAE of 0.046 eV are obtained with 300 training molecules (Table~\ref{tab:summary}, \textit{SI Appendix}, Figs.~S20--S21). Using a grouped 70/30 split, the $R^2$ values reach 0.943, 0.885, and 0.894 for polarizability, the HOMO--LUMO gap, and BDE, respectively. Compared with the property-specific models reported in the original studies, the latent representations yield competitive predictions, particularly for BDE (Table~\ref{tab:summary}). The molecular properties generally require more training data than the alloy properties, suggesting differences in how effectively the respective target properties are encoded in the latent representations.

The ability to predict these three properties from the same representation is particularly interesting given their different physical origins. Polarizability describes the electronic response of a molecule to an electric field and depends strongly on molecular size. Mean pooling does not explicitly retain molecular size, which may limit further improvements in predictive accuracy. The HOMO--LUMO gap, although not a direct training target of the foundation potential, is predicted with considerable accuracy, suggesting that the latent representations retain information about the molecular electronic environment. Finally, the prediction of C--F BDEs is notable because bond dissociation is a local chemical process, whereas the representation is obtained by averaging over all atoms in the molecule.

These observations suggest that representations learned by foundation interatomic potentials contain information relevant to molecular properties beyond their original training objectives. Further improvements may be achieved by adapting the pooling strategy to the physical nature of the target property, for example, by explicitly incorporating molecular size for extensive properties or retaining local atomic environments for bond-specific properties.

\begin{table}[tbp]
\caption{\textbf{GPR accuracy on latent representations and comparison with the source studies.} Top: training structures are drawn at random (one draw per $n$, seed 42); the test set is every remaining structure; $N$ is the number of labeled structures. Bottom: full-data splits against the purpose-built models of the source studies, the pseudo-density GPR of ref.~\citenum{Ray2026Manifolds} (RHEAs) and the spatial-correlation GPR (polarizability) and graph-feature random forest (BDE) of ref.~\citenum{Ray2026PFAS} (PFAS). MAE in the units of the top block; ---, not reported. NMAE is given in \textit{SI Appendix}, Tables~S9 and S12.}\label{tab:summary}
\begin{tabular*}{\textwidth}{@{\extracolsep\fill}lllrcccc@{}}
\toprule
 & & & & \multicolumn{2}{c}{$n = 100$} & \multicolumn{2}{c}{$n = 1{,}000$\textsuperscript{a}} \\
\cmidrule{5-6}\cmidrule{7-8}
Dataset & Target & Unit & $N$ & MAE & $R^2$ & MAE & $R^2$ \\
\midrule
RHEA $\mathcal{D}_4$ & Bulk modulus & GPa & 6,545 & 0.79 & 0.993 & 0.61 & 0.996 \\
RHEA $\mathcal{D}_4$ & Alloy formation energy & eV/cell & 6,545 & 0.74 & 0.993 & 0.35 & 0.998 \\
RHEA $\mathcal{D}_7$ & Bulk modulus & GPa & 12,012 & 1.22 & 0.997 & 0.79 & 0.999 \\
PFAS & HOMO--LUMO gap & eV & 6,923 & 0.72 & 0.483 & 0.38 & 0.828 \\
PFAS & Polarizability & Bohr$^3$ & 6,923 & 22.7 & 0.690 & 8.19 & 0.943 \\
PFAS & BDE & eV & 509 & 0.078 & 0.656 & 0.046 & 0.816 \\
\midrule
 & & & & \multicolumn{2}{c}{This work} & \multicolumn{2}{c}{Published} \\
\cmidrule{5-6}\cmidrule{7-8}
Dataset & Target & Split & $n_\text{train}$ & MAE & $R^2$ & MAE & $R^2$ \\
\midrule
RHEA $\mathcal{D}_4$ & Bulk modulus & random 80/20 & 5,236 & 0.69 & 0.996 & 1.41 & 0.98 \\
RHEA $\mathcal{D}_4$ & Alloy formation energy & random 80/20 & 5,236 & 0.33 & 0.998 & 1.23 & 0.97 \\
RHEA $\mathcal{D}_7$ & Bulk modulus & random 80/20 & 9,609 & 0.58 & 0.999 & ---\textsuperscript{b} & --- \\
PFAS & HOMO--LUMO gap & grouped 70/30 & 4,847 & 0.27 & 0.885 & --- & --- \\
PFAS & Polarizability & grouped 70/30 & 4,847 & 11.4 & 0.943 & 9.20\textsuperscript{c} & 0.92 \\
PFAS & BDE & grouped 70/30 & 355 & 0.040 & 0.894 & 0.070 & 0.87 \\
\bottomrule
\end{tabular*}
\addtabletext{\textsuperscript{a}For BDE, the largest training size is $n = 300$ (209 test molecules).}\par
\addtabletext{\textsuperscript{b}Reported only as transfer from $\mathcal{D}_4$ (NMAE 2.87--5.54\% after adding 20 $\mathcal{D}_7$ labels)\cite{Ray2026Manifolds}.}\par
\addtabletext{\textsuperscript{c}Different set of 626 PFAS (532 training, 94 test molecules)\cite{Raza2019PFAS,Ray2026PFAS}.}\par
\end{table}

\section*{Discussion}\label{sec:discussion}

Our results demonstrate that latent representations extracted from pretrained foundation MLIPs can be used to predict diverse chemical and materials properties without retraining the foundation model. A common extraction strategy yields accurate surrogate models for catalytic surfaces, high-entropy oxides, metal--organic frameworks, refractory high-entropy alloys, and fluorinated molecules. Particularly noteworthy is the prediction of molecular properties such as the HOMO--LUMO gap and polarizability and functionality such as methane uptake, which suggests that the representations encode information about chemical environments beyond that required for energy and force predictions. Furthermore, the results for high-entropy oxides demonstrate that supervised learning on latent representations of unrelaxed structures can yield more accurate predictions of relaxed DFT energies than direct application of the foundation potential.

The effectiveness of these representations depends on the physical nature of the target property and how atomic embeddings are combined. For N binding on alloy surfaces, combining the topmost and subsurface representations provides improved prediction accuracy. For methane uptake in MOFs, latent representations complement conventional descriptors of pore geometry and linker chemistry. For molecular properties, mean pooling does not explicitly preserve information about molecular size or distinguish individual chemical bonds, which may affect the prediction of polarizabilities and bond dissociation energies, respectively. These observations motivate the development of pooling strategies and the incorporation of complementary descriptors based on the physics of the property of interest.

The availability of latent representations without target property labels offers an opportunity to design data-efficient training sets. Among the sampling strategies investigated, $k$-means clustering provides the most consistent performance, suggesting that balancing diversity and representativeness can be more effective than preferentially sampling sparsely populated regions. The advantage depends on the system, target property, and training-set size. Comparisons between sampling strategies should also account for the fact that their test sets are not identical. In practical applications, label-free selection enables the initial reference calculations to be performed in parallel, followed by expansion of the training set through uncertainty-driven approaches or training of purpose-built models if needed.

The present study focuses on representations extracted from one family of foundation potentials. It will be interesting to investigate how the architecture, training data, training objectives, and prediction accuracy of different foundation models influence the information encoded in their latent spaces. Moreover, while our results establish the effectiveness of these representations for interpolation across large design spaces, their ability to generalize to previously unexplored compositions and chemical environments remains an open question. By separating the curation of chemical representations from the learning of individual target properties, latent representations from foundation models offer a route toward more transferable and data-efficient strategies for computational materials discovery.

\section*{Materials and Methods}
\subsection*{Foundation model and representation extraction}\label{sec:meth-features}
Representations were extracted with the LER package (\texttt{Latent Embeddings as Representations}; \href{https://github.com/liping-ai4cat/latent-embeddings-as-representations}{\codeurl{https://github.com/liping-ai4cat/latent-embeddings-as-representations}}), built on fairchem-core 2.16.0\cite{fairchem}, PyTorch 2.8.0\cite{Paszke2019PyTorch} and ASE 3.27\cite{Larsen2017ASE}. The UMA checkpoints were \texttt{uma-s-1p1} (surfaces, MOFs, and RHEAs), \texttt{uma-s-1p2p1} (HEOs), and \texttt{uma-m-1p1} (PFAS)\cite{Wood2025UMA}. The small model \texttt{uma-s-1p1} was used by default. The HEOs require the \texttt{oc22} task head, which first became available in the 1.2 release, so their features were extracted with \texttt{uma-s-1p2p1}. For the PFAS molecules, we used the medium model \texttt{uma-m-1p1}, which achieves higher energy and force accuracy than the small model on the OMol25 benchmarks\cite{Wood2025UMA} and is therefore better suited to structural relaxation before feature extraction.

A forward hook on \codeurl{output_heads["energyandforcehead"].head.energy_block[0]} records a 128-dimensional vector per atom. The UMA energy head is a multilayer neural network, Linear(128$\to$128)-SiLU-Linear(128$\to$128)-SiLU-Linear(128$\to$1); \texttt{energy\_block[0]} is the input layer of the energy prediction head, and its output is pooled over the selected atoms. For the Pt$_3M$(100) surfaces, atoms were selected by their ASE layer tags rather than by a height threshold, because relaxed top layers buckle by up to 0.74~\AA. No parameter of the UMA models is updated. The UMA checkpoint and task head used for each system are summarized in \textit{SI Appendix}, Table~S1.

\subsection*{Structural relaxation}\label{sec:meth-relax}
Structures were relaxed with the UMA model used for extraction\cite{Wood2025UMA} and the LBFGS optimizer (force threshold 0.05~eV~\AA$^{-1}$, at most 200 steps). The RHEA and PFAS features were extracted from the relaxed structures. The Pt$_3M$, HEO and MOF features were extracted from the unrelaxed structures; the Pt$_3M$ and HEO relaxations described below were used only for the relaxed-surface ablation and the UMA-relaxed baseline. RHEA structures were relaxed in cell and positions with the \texttt{omat} task head; for $\mathcal{D}_7$, 12,000 of 12,012 structures converged. PFAS molecules were relaxed in positions only with the \texttt{omol} task head. Total charge and spin multiplicity were set explicitly for every molecule, using the annotations in the source files (charge 0: 12,401; $-1$: 642; $-2$: 74; multiplicity 1: 11,981; 2: 1,136). The Pt$_3M$(100) surfaces were relaxed with the \texttt{oc20} task head without N adsorbates, with the bottom two layers fixed. The HEO surfaces were relaxed with the \texttt{oc22} task head, with all non-H atoms below $z = 3.7$~\AA{} fixed.

\subsection*{Datasets}\label{sec:meth-data}
\textbf{Pt$_3M$(100)}. Data from ref.~\citenum{Pillai2023aor}, computed with the DFT settings reported therein; $M \in \{$Sc, V, Cr, Mn, Fe, Co, Ni, Cu, Zn, Nb, Mo, Ru, Rh, Pd, Ag, Hf, Ta, W, Re, Os, Ir, Au, Cd, Tc$\}$, the transition metals tabulated in that study. Each surface is modeled as a 2$\times$2 cell with four metal layers; each labeled row contains N co-adsorbed with OH. The 885 labeled rows (510 bridge and 375 hollow N binding energies) correspond to 505 unique bare surfaces (504 for the bridge rows and 316 for the hollow rows). The representations describe the bare surface with the adsorbates removed, so rows that share a surface share a feature vector; all splits were therefore grouped by surface.

\noindent \textbf{HEOs}. Data from ref.~\citenum{Zhu2026JACS}: 2,908 surface models of (111)-terminated spinel high-entropy oxides with 130--132 atoms (*, *O, *OH intermediates), labeled with the DFT total energy of the relaxed structure, computed with the DFT settings reported therein. As in the source study, the target in meV/atom is predicted from the initial (unrelaxed) structure. The 300-structure test set of the source study was used only for testing. All splits were grouped on the geometry identifier of the source data, which gives 2,902 groups for the 2,908 structures. 

\noindent \textbf{MOFs}. The dataset of ref.~\citenum{Daru2026-xq}: 13,027 MOFs, each built from a single organic linker and a single metal node, with CH$_4$ uptakes (mmol~g$^{-1}$) from grand-canonical Monte Carlo simulations at 298~K and 1~bar reported in that study. The source study also provides 23 pore descriptors computed with Zeo++\cite{Willems2012Zeo} (probe radius 1.86~\AA) and linker descriptors computed with Mordred\cite{Moriwaki2018Mordred}. We use these as provided, with missing values replaced by the median and constant columns removed. Structures that differ only in their symmetry variant belong to the same framework, so the GPR splits were grouped by framework (11,193 frameworks), while the XGBoost comparison uses the random 80:15:5 split (random state 21) of the source study.

\noindent \textbf{RHEA}. $\mathcal{D}_4$ (Al--Nb--Ti--Zr, 6,545 SQS) and $\mathcal{D}_7$ (Mo--Nb--Ta--Ti--V--W--Zr, 12,012 SQS) from ref.~\citenum{Ray2026Manifolds}. Ground-truth bulk moduli and formation energies are the converged-DFT values of that study. The alloy datasets contain no duplicate structures, so their splits were not grouped.

\noindent \textbf{PFAS}. 13,117 structures compiled from the EPA/ERDC and literature datasets of refs.~\citenum{Raza2019PFAS,Ray2026PFAS} (HOMO--LUMO gap and polarizability at PM6; C--F BDE at B3LYP/def2-SV(P)); the labeled subsets are listed in \textit{SI Appendix}, Table~S2. BDE values were converted from kcal~mol$^{-1}$ to eV (1~kcal~mol$^{-1}$ = 0.0433641~eV). Because a small fraction of molecular geometries recur across the source databases, all small-molecule train--test splits (size sweeps, strategy comparison, and 70/30 benchmark) were grouped on geometry identity, defined as the hash of the UMA feature vector rounded to three decimal places, so that duplicate geometries are assigned exclusively to training or to test. This yields 11,983 unique geometries over the 13,117 rows.

\subsection*{Projection of the representation space}\label{sec:meth-projection}
For the cross-system map, \texttt{energy\_block[0]} representations of all five systems were extracted with \texttt{uma-s-1p1} and the \texttt{omat} task head and mean-pooled over all atoms, from the unrelaxed Pt$_3M$(100), HEO and MOF structures and the relaxed RHEA and PFAS structures (48,112 structures). The 128-dimensional vectors were standardized over all structures, reduced by PCA to 16 components (99.6\% of the variance) and embedded in two dimensions by t-SNE\cite{vanderMaaten2008tSNE} (perplexity 30, PCA initialization, random state 42), both implemented in scikit-learn\cite{Pedregosa2011sklearn}. Separation was quantified on balanced samples (500 structures per system, 20 repeats) by the fraction of the ten nearest neighbors in the map that belong to the same system and by the silhouette score\cite{Rousseeuw1987Silhouette}.

\subsection*{Regression models}\label{sec:meth-gpr}
We used exact GPR implemented in GPyTorch\cite{Gardner2018GPyTorch}, with a constant mean, a scaled squared-exponential kernel with automatic relevance determination (one length scale per feature dimension)\cite{Neal1996ARD,Rasmussen2006GPML} and a Gaussian likelihood. Hyperparameters were fitted by maximizing the exact marginal likelihood with Adam\cite{Kingma2014Adam} (learning rate 0.1, 200 iterations). Targets were standardized on each training set, and representations with a scaler fitted on all structures of each dataset; this uses no labels and reflects the screening setting, in which the full design space is known in advance. As baselines, we used random forest\cite{Breiman2001RF} (scikit-learn\cite{Pedregosa2011sklearn}) and XGBoost\cite{Chen2016XGBoost} for Pt$_3M$(100), tuned by grid search in an inner 3-fold split grouped by surface, and XGBoost with the published hyperparameters and split of ref.~\citenum{Daru2026-xq} for the MOFs. All splits were grouped as described in Datasets. We used a single 80/20 split and cross-validation with out-of-fold predictions pooled over all structures (5 and 10 folds for Pt$_3M$(100); 10 folds for the HEOs, whose external test set was predicted by the mean of the ten fold models). Paired differences between models were assessed with 95\% bootstrap confidence intervals\cite{Efron1979Bootstrap} (10,000 resamples) and the Wilcoxon signed-rank test\cite{Wilcoxon1945}.

\subsection*{Training-set selection}\label{sec:meth-sampling}
\textit{Random}: $n$ structures drawn uniformly; five draws per $n$ for the strategy comparison and for the learning curves of Fig.~\ref{fig:rhea}. The values in Table~\ref{tab:summary} and \textit{SI Appendix}, Tables~S9 and S12 are from one draw per $n$ (seed 42). \textit{Active learning}\cite{Lookman2019AL}: starting from four random structures, a GPR is refitted and the structures with the largest predictive standard deviation among the unlabelled pool are added, in batches of $\lceil (n-4)/25 \rceil$ (25 acquisition rounds in total, rather than one structure per round), until $n$ are held. Each stochastic strategy (random, active learning, $k$-means) was repeated five times per budget with distinct seeds; farthest-point sampling is deterministic and run once. \textit{FPS} and \textit{$k$-means}: farthest-point sampling\cite{Gonzalez1985FPS} and $k$-means clustering\cite{Lloyd1982kmeans} as implemented in the \texttt{divsel} function of the \texttt{Diversity-Selection} package\cite{Liu2026-COF999}, applied to the scaled representations with L2 normalization and squared Euclidean distances; for $k$-means, the structure closest to each of the $n$ centroids is selected. All strategies were evaluated on every unselected structure.

\subsection*{Error metrics}\label{sec:meth-metrics}
We report the mean absolute error (MAE), the root mean square error (RMSE), and the coefficient of determination ($R^2$) on the test set. The normalized MAE is defined as NMAE $= 100\,\% \times \mathrm{MAE}/|\bar{y}|$, where $\bar{y}$ is the mean of the test targets. NMAE depends on the offset of the target and is not comparable between targets; we use it only to compare methods on the same target. For the surface dataset, paired per-example differences were tested with the Wilcoxon signed-rank test.

\section*{Data, Materials, and Software Availability}
The latent representations, trained surrogate models, and computational results generated in this study are publicly available in a Zenodo repository: 10.5281/zenodo.25078338.
The package for extracting UMA latent embeddings of materials is publicly available on GitHub: \url{https://github.com/liping-ai4cat/latent-embeddings-as-representations}.

\section*{Author contributions}
L.L. conceived the study. L.L. developed the computational workflow. L.L. and P.R. performed all simulations and analysis. L.G. supervised the study and acquired funding. All authors reviewed, edited, and approved the manuscript.

\section*{Competing interests}
The authors declare no competing interests.

\section*{Acknowledgments}
This work was primarily supported by the Center for Advanced Materials for Environmental Solutions (CAMES) under grant number 300001407 (L.L. and L.G.) and the Center for Organic Battery Innovation (COBI) (P.R. and L.G.), funded by the Institute for Climate and Sustainable Growth at the University of Chicago. This material is based also upon work partially supported by the U.S. DOE, Office of Basic Energy Sciences, Division of Chemical Sciences, Geosciences, and Biosciences under Award Number USDOE/DE-SC0023382. The computational resources were provided by the University of Chicago’s Research Computing Center (RCC), the NVIDIA Brev platform via the NVIDIA academic grant program, and the National Energy Research Scientific Computing Center (NERSC), a DOE Office of Science User Facility supported by the Office of Science of the U.S. Department of Energy under Contract No. DE-AC02-05CH11231. H.X. acknowledges the support from the U.S. Department of Energy, Office of Basic Energy Sciences, under Contract No. DE-SC0023323. We thank Aniruddha Seal and Ankit Mathanker for constructive comments and discussions. We acknowledge the use of Claude Opus 5.5 (Anthropic) in developing and implementing the agentic workflow presented in this work. Claude was also used to assist with the preparation and editing of the manuscript. All scientific results and conclusions were reviewed and validated by the authors, who take full responsibility for the content of this work.

\bibliographystyle{unsrtnat}
\bibliography{sn-bibliography}

\begin{thebibliography}{72}
\providecommand{\natexlab}[1]{#1}
\providecommand{\url}[1]{\texttt{#1}}
\expandafter\ifx\csname urlstyle\endcsname\relax
  \providecommand{\doi}[1]{doi: #1}\else
  \providecommand{\doi}{doi: \begingroup \urlstyle{rm}\Url}\fi

\bibitem[G{\'o}mez-Bombarelli et~al.(2016)G{\'o}mez-Bombarelli,
  Aguilera-Iparraguirre, Hirzel, et~al.]{GomezBombarelli2016OLED}
Rafael G{\'o}mez-Bombarelli, Jorge Aguilera-Iparraguirre, Timothy~D. Hirzel,
  et~al.
\newblock Design of efficient molecular organic light-emitting diodes by a
  high-throughput virtual screening and experimental approach.
\newblock \emph{Nat. Mater.}, 15:\penalty0 1120--1127, 2016.
\newblock \doi{10.1038/nmat4717}.

\bibitem[Strieth-Kalthoff et~al.(2024)Strieth-Kalthoff, Hao, Rathore, Derasp,
  Gaudin, Angello, Seifrid, Trushina, Guy, Liu,
  et~al.]{StriethKalthoff2024Laser}
Felix Strieth-Kalthoff, Han Hao, Vandana Rathore, Joshua Derasp, Th{\'e}ophile
  Gaudin, Nicholas~H. Angello, Martin Seifrid, Ekaterina Trushina, Mason Guy,
  Junliang Liu, et~al.
\newblock Delocalized, asynchronous, closed-loop discovery of organic laser
  emitters.
\newblock \emph{Science}, 384\penalty0 (6697):\penalty0 eadk9227, 2024.
\newblock \doi{10.1126/science.adk9227}.

\bibitem[Gurnani et~al.(2024)Gurnani, Shukla, Kamal, Wu, Hao, Kuenneth,
  Aklujkar, Khomane, Daniels, Deshmukh, et~al.]{Gurnani2024Dielectrics}
Rishi Gurnani, Stuti Shukla, Deepak Kamal, Chao Wu, Jing Hao, Christopher
  Kuenneth, Pritish Aklujkar, Ashish Khomane, Robert Daniels, Ajinkya~A.
  Deshmukh, et~al.
\newblock {AI}-assisted discovery of high-temperature dielectrics for energy
  storage.
\newblock \emph{Nat. Commun.}, 15:\penalty0 6107, 2024.
\newblock \doi{10.1038/s41467-024-50413-x}.

\bibitem[Moosavi et~al.(2022)Moosavi, Novotny, Ongari, Moubarak, Asgari,
  Kadioglu, Charalambous, et~al.]{Moosavi2022HeatCapacity}
Seyed~Mohamad Moosavi, Bal{\'a}zs~{\'A}lmos Novotny, Daniele Ongari, Elias
  Moubarak, Mehrdad Asgari, {\"O}zge Kadioglu, Charithea Charalambous, et~al.
\newblock A data-science approach to predict the heat capacity of nanoporous
  materials.
\newblock \emph{Nat. Mater.}, 21:\penalty0 1419--1425, 2022.
\newblock \doi{10.1038/s41563-022-01374-3}.

\bibitem[Dar{\`u} et~al.(2026)Dar{\`u}, Ling, Wang, Magdalenski, Xie, Farha,
  Delferro, Anderson, and Gagliardi]{Daru2026-xq}
Andrea Dar{\`u}, Jianheng Ling, Xiaoliang Wang, Julian~S. Magdalenski, Haomiao
  Xie, Omar~K. Farha, Massimiliano Delferro, John~S. Anderson, and Laura
  Gagliardi.
\newblock End-to-end discovery of {MOFs} for ambient {CH$_4$} adsorption.
\newblock \emph{J. Am. Chem. Soc.}, 148\penalty0 (31):\penalty0 33284--33294,
  2026.
\newblock \doi{10.1021/jacs.6c07479}.

\bibitem[Zhang et~al.(2025)Zhang, Du, Xie, et~al.]{Zhang2025COF}
L.~Zhang, J.~Du, Z.~Xie, et~al.
\newblock Discovery of highly fluorescent covalent organic frameworks through
  {AI}-assisted iterative experiment--learning cycles.
\newblock \emph{Nat. Chem.}, 17:\penalty0 1645--1654, 2025.
\newblock \doi{10.1038/s41557-025-01974-x}.

\bibitem[Merchant et~al.(2023)Merchant, Batzner, Schoenholz, Aykol, Cheon, and
  Cubuk]{Merchant2023GNoME}
Amil Merchant, Simon Batzner, Samuel~S. Schoenholz, Muratahan Aykol, Gowoon
  Cheon, and Ekin~Dogus Cubuk.
\newblock Scaling deep learning for materials discovery.
\newblock \emph{Nature}, 624\penalty0 (7990):\penalty0 80--85, 2023.
\newblock \doi{10.1038/s41586-023-06735-9}.

\bibitem[Rao et~al.(2022)Rao, Tung, Xie, Wei, Zhang, Ferrari, Klaver,
  K{\"o}rmann, Sukumar, Kwiatkowski~da Silva, et~al.]{Rao2022HEA}
Ziyuan Rao, Po-Yen Tung, Ruiwen Xie, Ye~Wei, Hongbin Zhang, Alberto Ferrari,
  T.~P.~C. Klaver, Fritz K{\"o}rmann, Prithiv~Thoudden Sukumar, Alisson
  Kwiatkowski~da Silva, et~al.
\newblock Machine learning--enabled high-entropy alloy discovery.
\newblock \emph{Science}, 378\penalty0 (6615):\penalty0 78--85, 2022.
\newblock \doi{10.1126/science.abo4940}.

\bibitem[Barry et~al.(2026)Barry, Winter, Chandross, Gissinger, Kalidindi, and
  Kumar]{barry_data-driven_2026}
Matthew~C. Barry, Ian~S. Winter, Michael Chandross, Jacob~R. Gissinger,
  Surya~R. Kalidindi, and Satish Kumar.
\newblock Data-driven design of high entropy alloys using the voxelized atomic
  structure framework.
\newblock \emph{npj Comput. Mater.}, June 2026.
\newblock ISSN 2057-3960.
\newblock \doi{10.1038/s41524-026-02187-7}.

\bibitem[Zhu et~al.(2026)Zhu, Liu, Butrum-Griffith, Peng, Yang, Yan, Guo,
  Ramos, Huang, Hsieh, Jiang, Chen, Pink, Losovyj, Miller, Holewinski, Li,
  Wang, Xin, and Ye]{Zhu2026JACS}
Baixu Zhu, Liping Liu, Alex~N Butrum-Griffith, Zhengxing Peng, Feipeng Yang,
  Chenyu Yan, Huayu Guo, Nathanael~C Ramos, Chuanliang Huang, Yu-Hsuan Hsieh,
  Shan Jiang, Jun Chen, Maren Pink, Yaroslav Losovyj, Jeffrey~T Miller, Adam
  Holewinski, Ruipeng Li, Cheng Wang, Hongliang Xin, and Xingchen Ye.
\newblock Cooperative multimetal chemistry enables precision synthesis of
  high-entropy oxide nanocrystal catalysts.
\newblock \emph{J. Am. Chem. Soc.}, 148\penalty0 (31):\penalty0 33304--33318,
  2026.
\newblock \doi{10.1021/jacs.6c07729}.

\bibitem[Raza et~al.(2019)Raza, Bardhan, Xu, Yamijala, Lian, Kwon, and
  Wong]{Raza2019PFAS}
Azhar Raza, Sharmila Bardhan, Lihua Xu, Sharma S. R. K.~C. Yamijala, Chao Lian,
  Hyuna Kwon, and Bryan~M. Wong.
\newblock A machine learning approach for predicting defluorination of per- and
  polyfluoroalkyl substances ({PFAS}) for their efficient treatment and
  removal.
\newblock \emph{Environ. Sci. Technol. Lett.}, 6\penalty0 (10):\penalty0
  624--629, 2019.
\newblock \doi{10.1021/acs.estlett.9b00476}.

\bibitem[Ray et~al.(2026{\natexlab{a}})Ray, Castillo, Kolel-Veetil, and
  Kalidindi]{Ray2026PFAS}
Pranoy Ray, Andrew~R. Castillo, Manoj Kolel-Veetil, and Surya~R. Kalidindi.
\newblock {ML} workflows for screening degradation-relevant properties of
  forever chemicals.
\newblock \emph{Adv. Sci.}, page e23817, 2026{\natexlab{a}}.
\newblock \doi{10.1002/advs.202523817}.

\bibitem[Ray et~al.(2026{\natexlab{b}})Ray, Cavalli, Bizana, Castillo, Vyas,
  Siefert, Kalidindi, and Kolel-Veetil]{ray_unraveling_2026}
Pranoy Ray, Haden Cavalli, Gashaw Bizana, Andrew~R. Castillo, Shubham Vyas,
  Ronald~L. Siefert, Surya~R. Kalidindi, and Manoj Kolel-Veetil.
\newblock Unraveling the {PFAS} {Helix}: {A} {Statistical} {Approach}.
\newblock \emph{J. Chem. Inf. Model.}, September 2026{\natexlab{b}}.
\newblock ISSN 1549-9596.
\newblock \doi{10.1021/acs.jcim.6c01874}.

\bibitem[Zhong et~al.(2020)Zhong, Tran, Min, Wang, Wang, Dinh, De~Luna, Yu,
  et~al.]{Zhong2020CO2}
Miao Zhong, Kevin Tran, Yimeng Min, Chuhao Wang, Ziyun Wang, Cao-Thang Dinh,
  Phil De~Luna, Zongqian Yu, et~al.
\newblock Accelerated discovery of {CO$_2$} electrocatalysts using active
  machine learning.
\newblock \emph{Nature}, 581:\penalty0 178--183, 2020.
\newblock \doi{10.1038/s41586-020-2242-8}.

\bibitem[Pillai et~al.(2023)Pillai, Li, Wang, et~al.]{Pillai2023aor}
Hemanth~Somarajan Pillai, Yi~Li, Shih-Han Wang, et~al.
\newblock Interpretable design of {Ir}-free trimetallic electrocatalysts for
  ammonia oxidation with graph neural networks.
\newblock \emph{Nat. Commun.}, 14:\penalty0 792, 2023.
\newblock \doi{10.1038/s41467-023-36322-5}.

\bibitem[Ghiringhelli et~al.(2015)Ghiringhelli, Vybiral, Levchenko, Draxl, and
  Scheffler]{Ghiringhelli2015Descriptor}
Luca~M. Ghiringhelli, Jan Vybiral, Sergey~V. Levchenko, Claudia Draxl, and
  Matthias Scheffler.
\newblock Big data of materials science: Critical role of the descriptor.
\newblock \emph{Phys. Rev. Lett.}, 114\penalty0 (10):\penalty0 105503, 2015.
\newblock \doi{10.1103/PhysRevLett.114.105503}.

\bibitem[Ward et~al.(2016)Ward, Agrawal, Choudhary, and
  Wolverton]{Ward2016Magpie}
Logan Ward, Ankit Agrawal, Alok Choudhary, and Christopher Wolverton.
\newblock A general-purpose machine learning framework for predicting
  properties of inorganic materials.
\newblock \emph{npj Comput. Mater.}, 2:\penalty0 16028, 2016.
\newblock \doi{10.1038/npjcompumats.2016.28}.

\bibitem[Ward et~al.(2018)Ward, Dunn, Faghaninia, Zimmermann, Bajaj, Wang,
  Montoya, Chen, Bystrom, Dylla, Chard, Asta, Persson, Snyder, Foster, and
  Jain]{ward_matminer_2018}
Logan Ward, Alexander Dunn, Alireza Faghaninia, Nils E.~R. Zimmermann, Saurabh
  Bajaj, Qi~Wang, Joseph Montoya, Jiming Chen, Kyle Bystrom, Maxwell Dylla,
  Kyle Chard, Mark Asta, Kristin~A. Persson, G.~Jeffrey Snyder, Ian Foster, and
  Anubhav Jain.
\newblock Matminer: {An} open source toolkit for materials data mining.
\newblock \emph{Comput. Mater. Sci.}, 152:\penalty0 60--69, September 2018.
\newblock ISSN 0927-0256.
\newblock \doi{10.1016/j.commatsci.2018.05.018}.

\bibitem[Hammer and N{\o}rskov(1995)]{Hammer1995dband}
B.~Hammer and J.~K. N{\o}rskov.
\newblock Electronic factors determining the reactivity of metal surfaces.
\newblock \emph{Surf. Sci.}, 343\penalty0 (3):\penalty0 211--220, 1995.
\newblock \doi{10.1016/0039-6028(96)80007-0}.

\bibitem[Wang et~al.(2021)Wang, Pillai, Wang, Achenie, and Xin]{Wang2021TinNet}
Shih-Han Wang, Hemanth~Somarajan Pillai, Siwen Wang, Luke E.~K. Achenie, and
  Hongliang Xin.
\newblock Infusing theory into deep learning for interpretable reactivity
  prediction.
\newblock \emph{Nat. Commun.}, 12:\penalty0 5288, 2021.
\newblock \doi{10.1038/s41467-021-25639-8}.

\bibitem[Ouyang et~al.(2018)Ouyang, Curtarolo, Ahmetcik, Scheffler, and
  Ghiringhelli]{Ouyang2018SISSO}
Runhai Ouyang, Stefano Curtarolo, Emre Ahmetcik, Matthias Scheffler, and
  Luca~M. Ghiringhelli.
\newblock {SISSO}: A compressed-sensing method for identifying the best
  low-dimensional descriptor in an immensity of offered candidates.
\newblock \emph{Phys. Rev. Mater.}, 2\penalty0 (8):\penalty0 083802, 2018.
\newblock \doi{10.1103/PhysRevMaterials.2.083802}.

\bibitem[Bart{\'o}k et~al.(2013)Bart{\'o}k, Kondor, and
  Cs{\'a}nyi]{Bartok2013SOAP}
Albert~P. Bart{\'o}k, Risi Kondor, and G{\'a}bor Cs{\'a}nyi.
\newblock On representing chemical environments.
\newblock \emph{Phys. Rev. B}, 87\penalty0 (18):\penalty0 184115, 2013.
\newblock \doi{10.1103/PhysRevB.87.184115}.

\bibitem[De et~al.(2016)De, Bart{\'o}k, Cs{\'a}nyi, and
  Ceriotti]{De2016SOAPREMatch}
Sandip De, Albert~P. Bart{\'o}k, G{\'a}bor Cs{\'a}nyi, and Michele Ceriotti.
\newblock Comparing molecules and solids across structural and alchemical
  space.
\newblock \emph{Phys. Chem. Chem. Phys.}, 18\penalty0 (20):\penalty0
  13754--13769, 2016.
\newblock \doi{10.1039/c6cp00415f}.

\bibitem[Ray et~al.(2026{\natexlab{c}})Ray, Bhowmik, Suryanarayana, Kalidindi,
  and Medford]{Ray2026Manifolds}
Pranoy Ray, Sayan Bhowmik, Phanish Suryanarayana, Surya~R. Kalidindi, and
  Andrew~J. Medford.
\newblock Electronic manifolds for extrapolative alloy discovery.
\newblock \emph{Digit. Discov.}, 5\penalty0 (9):\penalty0 3850--3862, September
  2026{\natexlab{c}}.
\newblock ISSN 2635-098X.
\newblock \doi{10.1039/d6dd00105j}.

\bibitem[Musil et~al.(2018)Musil, De, Yang, Campbell, Day, and
  Ceriotti]{Musil2018MolCrystals}
F{\'e}lix Musil, Sandip De, Jack Yang, Joshua~E. Campbell, Graeme~M. Day, and
  Michele Ceriotti.
\newblock Machine learning for the structure--energy--property landscapes of
  molecular crystals.
\newblock \emph{Chem. Sci.}, 9\penalty0 (5):\penalty0 1289--1300, 2018.
\newblock \doi{10.1039/C7SC04665K}.

\bibitem[Musil et~al.(2021)Musil, Grisafi, Bart{\'o}k, Ortner, Cs{\'a}nyi, and
  Ceriotti]{Musil2021ChemRev}
Felix Musil, Andrea Grisafi, Albert~P. Bart{\'o}k, Christoph Ortner, G{\'a}bor
  Cs{\'a}nyi, and Michele Ceriotti.
\newblock Physics-inspired structural representations for molecules and
  materials.
\newblock \emph{Chem. Rev.}, 121\penalty0 (16):\penalty0 9759--9815, 2021.
\newblock \doi{10.1021/acs.chemrev.1c00021}.

\bibitem[Xie and Grossman(2018)]{Xie2018CGCNN}
Tian Xie and Jeffrey~C. Grossman.
\newblock Crystal graph convolutional neural networks for an accurate and
  interpretable prediction of material properties.
\newblock \emph{Phys. Rev. Lett.}, 120\penalty0 (14):\penalty0 145301, 2018.
\newblock \doi{10.1103/PhysRevLett.120.145301}.

\bibitem[Choudhary and DeCost(2021)]{Choudhary2021ALIGNN}
Kamal Choudhary and Brian DeCost.
\newblock Atomistic line graph neural network for improved materials property
  predictions.
\newblock \emph{npj Comput. Mater.}, 7:\penalty0 185, 2021.
\newblock \doi{10.1038/s41524-021-00650-1}.

\bibitem[Dunn et~al.(2020)Dunn, Wang, Ganose, Dopp, and Jain]{Dunn2020Matbench}
Alexander Dunn, Qi~Wang, Alex Ganose, Daniel Dopp, and Anubhav Jain.
\newblock Benchmarking materials property prediction methods: the {Matbench}
  test set and {Automatminer} reference algorithm.
\newblock \emph{npj Comput. Mater.}, 6:\penalty0 138, 2020.
\newblock \doi{10.1038/s41524-020-00406-3}.

\bibitem[Lookman et~al.(2019)Lookman, Balachandran, Xue, and
  Yuan]{Lookman2019AL}
Turab Lookman, Prasanna~V. Balachandran, Dezhen Xue, and Ruihao Yuan.
\newblock Active learning in materials science with emphasis on adaptive
  sampling using uncertainties for targeted design.
\newblock \emph{npj Comput. Mater.}, 5:\penalty0 21, 2019.
\newblock \doi{10.1038/s41524-019-0153-8}.

\bibitem[Noh et~al.(2024)Noh, Doan, Job, et~al.]{Noh2024Electrolyte}
J.~Noh, H.~A. Doan, H.~Job, et~al.
\newblock An integrated high-throughput robotic platform and active learning
  approach for accelerated discovery of optimal electrolyte formulations.
\newblock \emph{Nat. Commun.}, 15:\penalty0 2757, 2024.
\newblock \doi{10.1038/s41467-024-47070-5}.

\bibitem[Hacohen et~al.(2022)Hacohen, Dekel, and Weinshall]{Hacohen2022Budget}
Guy Hacohen, Avihu Dekel, and Daphna Weinshall.
\newblock Active learning on a budget: Opposite strategies suit high and low
  budgets.
\newblock In \emph{Proceedings of the 39th International Conference on Machine
  Learning (ICML)}, volume 162 of \emph{Proceedings of Machine Learning
  Research}, pages 8175--8195. PMLR, 2022.

\bibitem[Chen et~al.(2022)Chen, Bai, Huang, Lu, Wen, Yuille, and
  Zhou]{Chen2022ColdStart}
Liangyu Chen, Yutong Bai, Siyu Huang, Yongyi Lu, Bihan Wen, Alan Yuille, and
  Zongwei Zhou.
\newblock Making your first choice: To address cold start problem in vision
  active learning, 2022.
\newblock Medical Imaging with Deep Learning (MIDL) 2023.

\bibitem[Batatia et~al.(2025)]{Batatia2025MACEMP}
Ilyes Batatia et~al.
\newblock A foundation model for atomistic materials chemistry.
\newblock \emph{J. Chem. Phys.}, 163\penalty0 (18):\penalty0 184110, 2025.
\newblock \doi{10.1063/5.0297006}.

\bibitem[Neumann et~al.(2024)Neumann, Gin, Rhodes, Bennett, Li, Choubisa,
  Hussey, and Godwin]{Neumann2024Orb}
Mark Neumann, James Gin, Benjamin Rhodes, Steven Bennett, Zhiyi Li, Hitarth
  Choubisa, Arthur Hussey, and Jonathan Godwin.
\newblock Orb: A fast, scalable neural network potential, 2024.

\bibitem[Rhodes et~al.(2025)Rhodes, Vandenhaute, {\v{S}}imkus, Gin, Godwin,
  Duignan, and Neumann]{Rhodes2025Orbv3}
Benjamin Rhodes, Sander Vandenhaute, Vaidotas {\v{S}}imkus, James Gin, Jonathan
  Godwin, Tim Duignan, and Mark Neumann.
\newblock Orb-v3: atomistic simulation at scale, 2025.

\bibitem[Wood et~al.(2025)Wood, Dzamba, Fu, Gao, Shuaibi, Barroso-Luque,
  Abdelmaqsoud, Gharakhanyan, Kitchin, Levine, Michel, Sriram, Cohen, Das,
  Sahoo, Rizvi, Ulissi, and Zitnick]{Wood2025UMA}
Brandon~M. Wood, Misko Dzamba, Xiang Fu, Meng Gao, Muhammed Shuaibi, Luis
  Barroso-Luque, Kareem Abdelmaqsoud, Vahe Gharakhanyan, John~R. Kitchin,
  Daniel~S. Levine, Kyle Michel, Anuroop Sriram, Taco Cohen, Abhishek Das,
  Sushree~Jagriti Sahoo, Ammar Rizvi, Zachary~W. Ulissi, and C.~Lawrence
  Zitnick.
\newblock {UMA}: A family of universal models for atoms.
\newblock In \emph{Advances in Neural Information Processing Systems 38
  (NeurIPS 2025)}, pages 143528--143564, 2025.
\newblock \doi{10.52202/085713-4310}.

\bibitem[Chanussot et~al.(2021)Chanussot, Das, Goyal, Lavril, Shuaibi, Riviere,
  Tran, Heras-Domingo, Ho, Hu, et~al.]{Chanussot2021OC20}
Lowik Chanussot, Abhishek Das, Siddharth Goyal, Thibaut Lavril, Muhammed
  Shuaibi, Morgane Riviere, Kevin Tran, Javier Heras-Domingo, Caleb Ho, Weihua
  Hu, et~al.
\newblock Open catalyst 2020 ({OC20}) dataset and community challenges.
\newblock \emph{ACS Catal.}, 11\penalty0 (10):\penalty0 6059--6072, 2021.
\newblock \doi{10.1021/acscatal.0c04525}.

\bibitem[Barroso-Luque et~al.(2024)]{BarrosoLuque2024OMat24}
Luis Barroso-Luque et~al.
\newblock Open materials 2024 ({OMat24}) inorganic materials dataset and
  models, 2024.

\bibitem[Levine et~al.(2025)]{Levine2025OMol25}
Daniel~S. Levine et~al.
\newblock The open molecules 2025 ({OMol25}) dataset, evaluations, and models,
  2025.

\bibitem[Sriram et~al.(2026)Sriram, Brabson, Yu, Choi, Abdelmaqsoud, Moubarak,
  de~Haan, L{\"o}we, Brehmer, Shuaibi, Kitchin, Welling, Zitnick, Ulissi,
  Medford, and Sholl]{Sriram2025ODAC25}
Anuroop Sriram, Logan~M. Brabson, Xiaohan Yu, Sihoon Choi, Kareem Abdelmaqsoud,
  Elias Moubarak, Pim de~Haan, Sindy L{\"o}we, Johann Brehmer, Muhammed
  Shuaibi, John~R. Kitchin, Max Welling, C.~Lawrence Zitnick, Zachary Ulissi,
  Andrew~J. Medford, and David~S. Sholl.
\newblock An open dataset of gas adsorption in deformable metal--organic
  frameworks for direct air capture.
\newblock \emph{Nat. Chem. Eng.}, 3\penalty0 (11):\penalty0 656--667, 2026.
\newblock \doi{10.1038/s44286-026-00445-5}.

\bibitem[Gharakhanyan et~al.(2026)]{Gharakhanyan2026OMC25}
Vahe Gharakhanyan et~al.
\newblock Open molecular crystals 2025 ({OMC25}) dataset and models.
\newblock \emph{Sci. Data}, 2026.
\newblock \doi{10.1038/s41597-026-06628-2}.

\bibitem[Radova et~al.(2025)Radova, Stark, Allen, Maurer, and
  Bart{\'o}k]{Radova2025FrozenTL}
Mariia Radova, Wojciech~G. Stark, Connor~S. Allen, Reinhard~J. Maurer, and
  Albert~P. Bart{\'o}k.
\newblock Fine-tuning foundation models of materials interatomic potentials
  with frozen transfer learning.
\newblock \emph{npj Comput. Mater.}, 11:\penalty0 237, 2025.
\newblock \doi{10.1038/s41524-025-01727-x}.

\bibitem[Novelli et~al.(2025)Novelli, Meanti, Buigues, Rosasco, Parrinello,
  Pontil, and Bonati]{Novelli2025franken}
Pietro Novelli, Giacomo Meanti, Pedro~J. Buigues, Lorenzo Rosasco, Michele
  Parrinello, Massimiliano Pontil, and Luigi Bonati.
\newblock Fast and {Fourier} features for transfer learning of interatomic
  potentials.
\newblock \emph{npj Comput. Mater.}, 11:\penalty0 293, 2025.
\newblock \doi{10.1038/s41524-025-01779-z}.

\bibitem[Varga-Umbrich et~al.(2026)Varga-Umbrich, Surana, Duckworth, Tilly,
  Peltre, and Weller-Davies]{VargaUmbrich2026PretrainedAL}
Eszter Varga-Umbrich, Shikha Surana, Paul Duckworth, Jules Tilly, Olivier
  Peltre, and Zachary Weller-Davies.
\newblock Pretrained model representations as acquisition signals for active
  learning of {MLIPs}, 2026.

\bibitem[Alvi et~al.(2027)Alvi, Janssen, Perez, Allaire, and
  Arroyave]{Alvi2026SurrogateGated}
Sk~Md Ahnaf~Akif Alvi, Jan Janssen, Danny Perez, Douglas Allaire, and Raymundo
  Arroyave.
\newblock Surrogate-gated generation and foundation-model embeddings for
  {Bayesian} materials design.
\newblock \emph{Digit. Discov.}, 2027.
\newblock \doi{10.1039/d6dd00590j}.

\bibitem[Alekseev et~al.(2026)Alekseev, Chepkasov, and
  Kvashnin]{Alekseev2026-ar}
Daniil~S. Alekseev, Ilya~V. Chepkasov, and Alexander~G. Kvashnin.
\newblock {ML}-{COHP}: predicting bond descriptors using latent space of a
  universal interatomic potentials, 2026.

\bibitem[Banjafar and von Rudorff(2026)]{Banjafar2026-sq}
Ali Banjafar and Guido~Falk von Rudorff.
\newblock Property-specific molecular representations via feature-space
  transfer compression, 2026.

\bibitem[Witman et~al.(2026)Witman, Pujet, Rowberg, Sutton, Varley, Lany, and
  Wexler]{Witman2026TLDefects}
Matthew~D. Witman, Sebastian Pujet, Andrew J.~E. Rowberg, Christopher Sutton,
  Joel~B. Varley, Stephan Lany, and Robert~B. Wexler.
\newblock Transfer learning on universal interatomic potential embeddings
  improves generalization in structure-property defect models.
\newblock ChemRxiv preprint, 2026.

\bibitem[Stepurko and Laulainen(2026)]{Stepurko2026Decodable}
Natalija Stepurko and Joonatan E.~M. Laulainen.
\newblock Out-of-training properties in frozen interatomic potential embeddings
  are decodable and ordered by physical scale, 2026.
\newblock AI4Mat and AI4Science workshops, NeurIPS 2026.

\bibitem[van~der Maaten and Hinton(2008)]{vanderMaaten2008tSNE}
Laurens van~der Maaten and Geoffrey Hinton.
\newblock Visualizing data using t-{SNE}.
\newblock \emph{J. Mach. Learn. Res.}, 9\penalty0 (86):\penalty0 2579--2605,
  2008.

\bibitem[Tran et~al.(2023)Tran, Lan, Shuaibi, Wood, Goyal, Das, Heras-Domingo,
  Kolluru, Rizvi, Shoghi, Sriram, Therrien, Abed, Voznyy, Sargent, Ulissi, and
  Zitnick]{Tran2023-oc22}
Richard Tran, Janice Lan, Muhammed Shuaibi, Brandon~M Wood, Siddharth Goyal,
  Abhishek Das, Javier Heras-Domingo, Adeesh Kolluru, Ammar Rizvi, Nima Shoghi,
  Anuroop Sriram, Félix Therrien, Jehad Abed, Oleksandr Voznyy, Edward~H
  Sargent, Zachary Ulissi, and C~Lawrence Zitnick.
\newblock The open catalyst 2022 ({OC22}) dataset and challenges for oxide
  electrocatalysts.
\newblock \emph{ACS Catal.}, 13\penalty0 (5):\penalty0 3066--3084, 2023.
\newblock \doi{10.1021/acscatal.2c05426}.

\bibitem[Niu et~al.(2019)Niu, Cui, Pham, Lan, Xing, Forrest, Wojtas, Space, and
  Ma]{cuatc}
Zheng Niu, Xili Cui, Tony Pham, Pui~Ching Lan, Huabin Xing, Katherine~A.
  Forrest, Lukasz Wojtas, Brian Space, and Shengqian Ma.
\newblock A metal–organic framework based methane nano-trap for the capture
  of coal-mine methane.
\newblock \emph{Angew. Chem. Int. Ed.}, 58\penalty0 (30):\penalty0
  10138--10141, 2019.
\newblock \doi{https://doi.org/10.1002/anie.201904507}.

\bibitem[Zunger et~al.(1990)Zunger, Wei, Ferreira, and Bernard]{Zunger1990SQS}
Alex Zunger, S.-H. Wei, L.~G. Ferreira, and James~E. Bernard.
\newblock Special quasirandom structures.
\newblock \emph{Phys. Rev. Lett.}, 65\penalty0 (3):\penalty0 353--356, 1990.
\newblock \doi{10.1103/PhysRevLett.65.353}.

\bibitem[{FAIR Chemistry}(2025)]{fairchem}
{FAIR Chemistry}.
\newblock fairchem: {FAIR} chemistry's library of machine learning methods for
  chemistry, 2025.
\newblock Version 2.16.0 used in this work.

\bibitem[Paszke et~al.(2019)Paszke, Gross, Massa, Lerer, Bradbury, Chanan,
  Killeen, Lin, Gimelshein, Antiga, Desmaison, K{\"o}pf, Yang, DeVito, Raison,
  Tejani, Chilamkurthy, Steiner, Fang, Bai, and Chintala]{Paszke2019PyTorch}
Adam Paszke, Sam Gross, Francisco Massa, Adam Lerer, James Bradbury, Gregory
  Chanan, Trevor Killeen, Zeming Lin, Natalia Gimelshein, Luca Antiga, Alban
  Desmaison, Andreas K{\"o}pf, Edward Yang, Zachary DeVito, Martin Raison,
  Alykhan Tejani, Sasank Chilamkurthy, Benoit Steiner, Lu~Fang, Junjie Bai, and
  Soumith Chintala.
\newblock {PyTorch}: An imperative style, high-performance deep learning
  library.
\newblock In \emph{Advances in Neural Information Processing Systems 32
  (NeurIPS)}, pages 8024--8035. Curran Associates, Inc., 2019.

\bibitem[Larsen et~al.(2017)Larsen, Mortensen, Blomqvist,
  et~al.]{Larsen2017ASE}
Ask~Hjorth Larsen, Jens~J{\o}rgen Mortensen, Jakob Blomqvist, et~al.
\newblock The atomic simulation environment---a {P}ython library for working
  with atoms.
\newblock \emph{J. Phys.: Condens. Matter}, 29\penalty0 (27):\penalty0 273002,
  2017.
\newblock \doi{10.1088/1361-648X/aa680e}.

\bibitem[Willems et~al.(2012)Willems, Rycroft, Kazi, Meza, and
  Haranczyk]{Willems2012Zeo}
Thomas~F. Willems, Chris~H. Rycroft, Michaeel Kazi, Juan~C. Meza, and Maciej
  Haranczyk.
\newblock Algorithms and tools for high-throughput geometry-based analysis of
  crystalline porous materials.
\newblock \emph{Microporous Mesoporous Mater.}, 149\penalty0 (1):\penalty0
  134--141, 2012.
\newblock \doi{10.1016/j.micromeso.2011.08.020}.

\bibitem[Moriwaki et~al.(2018)Moriwaki, Tian, Kawashita, and
  Takagi]{Moriwaki2018Mordred}
Hirotomo Moriwaki, Yu-Shi Tian, Norihito Kawashita, and Tatsuya Takagi.
\newblock Mordred: a molecular descriptor calculator.
\newblock \emph{J. Cheminform.}, 10\penalty0 (1):\penalty0 4, 2018.
\newblock \doi{10.1186/s13321-018-0258-y}.

\bibitem[Pedregosa et~al.(2011)Pedregosa, Varoquaux, Gramfort, Michel, Thirion,
  Grisel, Blondel, Prettenhofer, Weiss, Dubourg, Vanderplas, Passos,
  Cournapeau, Brucher, Perrot, and Duchesnay]{Pedregosa2011sklearn}
Fabian Pedregosa, Ga{\"e}l Varoquaux, Alexandre Gramfort, Vincent Michel,
  Bertrand Thirion, Olivier Grisel, Mathieu Blondel, Peter Prettenhofer, Ron
  Weiss, Vincent Dubourg, Jake Vanderplas, Alexandre Passos, David Cournapeau,
  Matthieu Brucher, Matthieu Perrot, and {\'E}douard Duchesnay.
\newblock Scikit-learn: Machine learning in {P}ython.
\newblock \emph{J. Mach. Learn. Res.}, 12:\penalty0 2825--2830, 2011.

\bibitem[Rousseeuw(1987)]{Rousseeuw1987Silhouette}
Peter~J. Rousseeuw.
\newblock Silhouettes: A graphical aid to the interpretation and validation of
  cluster analysis.
\newblock \emph{J. Comput. Appl. Math.}, 20:\penalty0 53--65, 1987.
\newblock \doi{10.1016/0377-0427(87)90125-7}.

\bibitem[Gardner et~al.(2018)Gardner, Pleiss, Bindel, Weinberger, and
  Wilson]{Gardner2018GPyTorch}
Jacob~R. Gardner, Geoff Pleiss, David Bindel, Kilian~Q. Weinberger, and
  Andrew~Gordon Wilson.
\newblock {GPyTorch}: Blackbox matrix-matrix gaussian process inference with
  {GPU} acceleration.
\newblock In \emph{Advances in Neural Information Processing Systems 31
  (NeurIPS)}, pages 7576--7586. Curran Associates, Inc., 2018.

\bibitem[Neal(1996)]{Neal1996ARD}
Radford~M. Neal.
\newblock \emph{Bayesian Learning for Neural Networks}, volume 118 of
  \emph{Lecture Notes in Statistics}.
\newblock Springer, New York, 1996.
\newblock \doi{10.1007/978-1-4612-0745-0}.

\bibitem[Rasmussen and Williams(2006)]{Rasmussen2006GPML}
Carl~Edward Rasmussen and Christopher K.~I. Williams.
\newblock \emph{Gaussian Processes for Machine Learning}.
\newblock MIT Press, Cambridge, MA, 2006.
\newblock \doi{10.7551/mitpress/3206.001.0001}.

\bibitem[Kingma and Ba(2014)]{Kingma2014Adam}
Diederik~P. Kingma and Jimmy Ba.
\newblock Adam: A method for stochastic optimization, 2014.
\newblock ICLR 2015.

\bibitem[Breiman(2001)]{Breiman2001RF}
Leo Breiman.
\newblock Random forests.
\newblock \emph{Mach. Learn.}, 45:\penalty0 5--32, 2001.
\newblock \doi{10.1023/A:1010933404324}.

\bibitem[Chen and Guestrin(2016)]{Chen2016XGBoost}
Tianqi Chen and Carlos Guestrin.
\newblock {XGBoost}: A scalable tree boosting system.
\newblock In \emph{Proceedings of the 22nd ACM SIGKDD International Conference
  on Knowledge Discovery and Data Mining}, pages 785--794. ACM, 2016.
\newblock \doi{10.1145/2939672.2939785}.

\bibitem[Efron(1979)]{Efron1979Bootstrap}
Bradley Efron.
\newblock Bootstrap methods: Another look at the jackknife.
\newblock \emph{Ann. Stat.}, 7\penalty0 (1):\penalty0 1--26, 1979.
\newblock \doi{10.1214/aos/1176344552}.

\bibitem[Wilcoxon(1945)]{Wilcoxon1945}
Frank Wilcoxon.
\newblock Individual comparisons by ranking methods.
\newblock \emph{Biom. Bull.}, 1\penalty0 (6):\penalty0 80--83, 1945.
\newblock \doi{10.2307/3001968}.

\bibitem[Gonzalez(1985)]{Gonzalez1985FPS}
Teofilo~F. Gonzalez.
\newblock Clustering to minimize the maximum intercluster distance.
\newblock \emph{Theor. Comput. Sci.}, 38:\penalty0 293--306, 1985.
\newblock \doi{10.1016/0304-3975(85)90224-5}.

\bibitem[Lloyd(1982)]{Lloyd1982kmeans}
Stuart~P. Lloyd.
\newblock Least squares quantization in {PCM}.
\newblock \emph{IEEE Trans. Inf. Theory}, 28\penalty0 (2):\penalty0 129--137,
  1982.
\newblock \doi{10.1109/TIT.1982.1056489}.

\bibitem[Liu et~al.(2026)Liu, Zhou, Daglar, Siepmann, Yaghi, and
  Gagliardi]{Liu2026-COF999}
Liping Liu, Zihui Zhou, Hilal Daglar, Ilja Siepmann, Omar~M. Yaghi, and Laura
  Gagliardi.
\newblock Molecular origins of {CO$_2$} capture behavior in amine-appended
  nanoporous frameworks.
\newblock ChemRxiv preprint, 2026.

\end{thebibliography}

\end{document}